*Working Paper*

# The Spatial Dynamics of Affordability: An Economic Model of Housing, Commuting, and Residential Mobility

**Shawn Berry, DBA[1]***

**December 19, 2026**

[1]William Howard Taft University, Lakewood CO, USA

*Correspondence: shawnpberry@gmail.com

**Keywords: Housing affordability; spatial economics; residential migration; commuting costs; affordability zones; residential decentralization; bid-rent theory; urban geography; economic geography.**

---

## Abstract

This study extends the income-based commuting distance model formulated by Berry (2022) by proposing an integrated spatial economic framework. This framework incorporates shelter costs, commuting expenditures, and income to analyze shifting affordability zones and their implications for residential mobility. Anchored in classical bid-rent theory and microeconomic comparative-static analysis, the model delineates geographical boundaries where shelter and commuting expenditures align with income-based affordability constraints. Utilizing census and migration data from Toronto and adjacent Ontario communities between 2016 and 2021, the empirical analysis uncovers statistically significant nonlinear relationships between shelter costs and distance, as well as heterogeneous changes in migration and automobile commuting. The results illustrate how increasing shelter and transportation costs can restrict or eliminate spatially viable residential options, particularly for lower-income households, although income growth can alleviate these constraints. This model contributes to urban and regional economics by offering a potentially transferable framework for partially explaining residential decentralization, evolving commuting patterns, and the spatial redistribution of housing demand.

## 1. Introduction

Housing affordability is fundamentally spatial, as decisions regarding residential location link shelter expenditures with access to employment and the associated transportation costs (Alonso, 1964; Coulombel, 2018; Muth, 1969). Classical monocentric urban theory posits that households balance proximity to employment centers against housing or land costs, resulting in the capitalization of central location accessibility advantages into higher prices and rents (Alonso, 1964; Mills, 1967; Muth, 1969). Brueckner (1987) offers a comprehensive theoretical analysis of the Muth–Mills model, illustrating the impact of the economic trade-off between housing prices and commuting costs on urban spatial equilibrium. Contemporary empirical studies continue to demonstrate that employment accessibility is reflected in housing values and that commuting costs affect households' willingness to pay for specific locations (Yinger, 2021). As a result, households seeking more affordable housing may choose to reside farther from major employment centers, although the savings on housing may be offset by increased commuting expenses (Coulombel, 2018; Mattingly & Morrissey, 2014).

The housing–transportation trade-off is particularly pertinent in contexts where automobile travel serves as a crucial link between residential areas and metropolitan employment centers. Transportation expenditures are intrinsically connected to housing, as increased residential distance from employment sites can lead to longer commuting distances and higher mobility costs (Mattingly & Morrissey, 2014). Studies that integrate housing and transportation expenditures reveal that assessments of spatial affordability can differ significantly when commuting costs are factored in, as opposed to evaluations based solely on housing costs (Mattingly & Morrissey, 2014). Coulombel (2018), employing a monocentric framework, also illustrates the necessity of jointly considering housing and transportation expenditures when assessing housing accessibility. Furthermore, elevated housing costs in employment centers may correlate with extended commuting distances as households adjust their residential locations (Ahrens & Lyons, 2021), and commuting distance itself systematically varies with household income (Carra et al., 2016). These findings suggest that the affordability of a residential location is contingent not merely on shelter costs or distance in isolation, but rather on the interplay among housing costs, commuting expenses, accessibility, and household resources.

Household income delineates the budgetary constraints within which spatial trade-offs are made. Housing affordability is typically quantified using housing-cost-to-income ratios, although these metrics are inherently simplified representations of a household's ability to satisfy both housing and non-housing needs (Stone, 2006; Gan & Hill, 2009). The prevalent 30% shelter-cost threshold serves as a clear benchmark for identifying housing-cost burdens; however, a uniform percentage fails to fully consider variations in absolute income, household composition, or essential non-housing expenditures (Stone, 2006). Gan and Hill (2009) similarly illustrate that affordability can differ significantly across the income spectrum, and metrics based on representative or median households may obscure affordability issues among lower-income households. Consequently, within the current framework, the 30% threshold should be viewed as an analytical income constraint rather than a universal indicator of household welfare. This limitation is particularly pertinent when transportation expenditures systematically vary with residential location. A household might reduce shelter costs by relocating farther from an employment center, yet simultaneously increase the income required for transportation, thereby negating or nullifying the perceived affordability benefit of peripheral housing (Mattingly & Morrissey, 2014; Coulombel, 2018). The literature thus advocates for expanding the affordability inquiry from whether shelter expenditure alone is affordable to whether housing and the mobility necessary for employment access are jointly compatible with household resources (Coulombel, 2018; Mattingly & Morrissey, 2014). The relationship between housing affordability and commuting distance highlights the spatial trade-offs households face when balancing residential expenditures against accessibility to employment opportunities (Blumenberg & Wander, 2022). Commuting costs significantly affect geographical sorting in housing markets by influencing household decisions regarding residential locations and the balance between housing expenses and employment accessibility (Blake, 2019). Indeed, the foundational material of the present study underscores that housing-only affordability measures may misclassify suburban or exurban locations when significant commuting and automobile expenses are omitted.

This study builds upon the spatial economic framework established by Berry (2022), which analyzed the impact of variations in shelter costs, commuting expenses, and income on the geographical limits of economically viable residential areas. This research enhances the framework by incorporating further theoretical formalization, conducting an updated empirical analysis with 2016 and 2021 census data, implementing additional statistical robustness procedures, and investigating the relationship between changing affordability zones, residential migration, and commuting behavior. This study advances a spatial affordability-zones model that incorporates shelter costs, automobile commuting costs, distance, and household income within a unified microeconomic framework. The model is grounded in bid-rent theory and adapts the graphical logic of classical microeconomic analysis, where functional relationships are depicted as curves, and economically significant outcomes are determined by intersections, constraints, and shifts in these curves (Bilas, 1967; Varian, 1992). Graphical cost-curve analysis has traditionally offered a concise method for illustrating how costs fluctuate with an underlying economic quantity and for identifying economically significant points from the relationships among curves (Bilas, 1967; Viner, 1931). This model extends this analytical logic from the traditional quantity–cost context to a spatial context: distance substitutes for output on the horizontal axis, while shelter costs, commuting costs, and the household income constraint are depicted on the vertical axis. This adaptation enables the application of established microeconomic graphical reasoning to the geography of metropolitan affordability.

Within this framework, the cost of shelter is conceptualized as a function of the distance from the metropolitan employment center. This is consistent with bid-rent theory and supported by empirical evidence indicating that employment accessibility is incorporated into housing values (Alonso, 1964; Muth, 1969; Yinger, 2021). The cost of automobile commuting increases with distance, reflecting the additional transportation resources necessary to maintain employment access from more remote residential locations (Carra et al., 2016; Coulombel, 2018). Household income imposes a budget constraint, against which these spatial cost relationships can be assessed, aligning with microeconomic consumer theory where feasible choices are limited by available resources (Varian, 1992). The intersections of the cost curves and the income constraint delineate economically significant spatial boundaries rather than output levels: the inner shelter-affordability boundary, the outer shelter-affordability boundary, and the commuting-cost boundary. The model incorporates the comparative-static logic typical of microeconomic analysis. Comparative statics examines how an equilibrium or economically significant outcome is affected by a change in an exogenous parameter, while other conditions remain constant (Varian, 1992). When applied spatially, an increase in shelter costs results in a shift in the locations of and a rise in automobile commuting costs causes an inward shift; and an increase in household income relaxes the budget constraint, potentially expanding the feasible residential and commuting zones. This framework integrates the spatial reasoning of bid-rent theory with the cost-curve, budget-constraint, and comparative-static methods of microeconomics. Its contribution lies not in reinterpreting conventional firm cost curves as household costs, but in adapting their graphical analytical structure to demonstrate how variations in shelter costs, commuting costs, and income modify the spatial boundaries of metropolitan affordability. The intersections of these relationships define three conceptually distinct spatial boundaries. The inner shelter-affordability boundary, , identifies where shelter costs first satisfy the specified income constraint as distance from the metropolitan centre increases, while identifies the corresponding outer shelter-affordability boundary under a nonlinear shelter-cost function. The commuting boundary, , identifies the distance at which automobile commuting costs reach the specified household budget constraint. These boundaries are comparative-static rather than fixed: changes in housing costs, transportation costs, or household income alter the spatial extent of affordability. This treatment is consistent with urban economic theory in which residential location reflects adjustments to housing prices, transportation costs, income, and accessibility rather than distance alone (Alonso, 1964; Coulombel, 2018; Muth, 1969).

The model's contribution lies not in the isolated assertion that housing costs are influenced by accessibility, commuting costs by distance, or affordability by household income, as these relationships are well-documented in urban and housing literature (Alonso, 1964; Carra et al., 2016; Stone, 2006; Yinger, 2021). Instead, the model synthesizes these elements into a concise spatial framework, wherein empirically quantifiable shelter and commuting cost functions interact with an income constraint to delineate explicit affordability-zone boundaries. This approach links bid-rent theory with housing-plus-transportation and income-based affordability methodologies (Coulombel, 2018; Mattingly & Morrissey, 2014; Stone, 2006).

Consequently, the framework reorients the analytical focus from assessing whether housing alone meets a predetermined affordability ratio to addressing a spatially explicit inquiry:

# 2. Literature Review

## 2.1 Housing Affordability Measurement and Income Constraints

Housing affordability is typically assessed by examining the relationship between household income and shelter expenditures. The housing-cost-to-income ratio is the most commonly used metric, categorizing households that allocate 30% or more of their gross income to shelter as experiencing housing-cost burdens. Income-based housing affordability thresholds are a well-established component of public policy. Housing expenditures that surpass 50% of household income are identified as a marker of severe housing cost burden (U.S. Department of Housing and Urban Development, 2007). This threshold is prevalent due to its simplicity, transparency, and utility in comparing affordability across different geographical areas and time periods. However, its validity as a universal affordability standard has been challenged, given the significant variations in household income, composition, and essential nonhousing expenditures (Stone, 2006; Gan & Hill, 2009).

A primary limitation of the ratio approach lies in its inability to differentiate between housing-cost burdens and genuine financial hardship. Households with higher incomes may surpass the 30% threshold yet still possess adequate resources for other necessities. In contrast, lower-income households might face financial hardship even if they allocate less than 30% of their income to housing. Stone (2006) addresses this limitation by proposing the residual-income approach, which assesses affordability based on the resources remaining after shelter expenses. Similarly, Kutty (2005) defines housing-induced poverty as the financial deprivation that occurs when housing costs reduce a household's remaining income below an acceptable standard. These perspectives demonstrate that affordability is contingent not only on the proportion of income devoted to housing but also on the sufficiency of income left for other essential expenditures.

The distinction is especially pertinent to spatial affordability analysis, as transportation expenditures fluctuate based on residential location. A household that relocates to a more affordable community may meet the traditional housing affordability threshold but incur increased commuting costs. The limitations of conventional expenditure-to-income ratios are further addressed by Padley et al. (2019), who propose a residual-income approach to housing affordability based on the Minimum Income Standard. Their framework recognizes that households' capacity to afford housing is contingent upon their ability to satisfy other essential expenditure requirements and maintain an acceptable standard of living. This perspective reinforces the importance of income heterogeneity in determining housing affordability and provides further theoretical motivation for examining how shelter and transportation expenditures jointly constrain the geographical feasibility of residential locations. Therefore, the 30% benchmark should be viewed as a descriptive measure of housing-cost burden rather than a complete indicator of household affordability. This limitation underscores the need to integrate income constraints and transportation expenditures into a comprehensive spatial affordability framework.

## 2.2 Urban Spatial Economics and Housing-Cost Gradients

The association between housing costs and geographical distance is rooted in classical urban economic theory. Monocentric urban models, as developed by Alonso (1964), Mills (1967), and Muth (1969), elucidate residential location choices through a trade-off between housing expenditures and accessibility to employment centers. Typically, households are willing to incur higher housing costs in central areas to benefit from reduced commuting expenses, resulting in a decreasing land-rent or housing-price gradient with increasing distance from the metropolitan center. This relationship forms the theoretical basis for representing shelter costs as a function of distance, denoted by $(R(d))$.Recent empirical studies substantiate the integration of employment accessibility into residential property values. Yinger (2021) illustrates that housing prices are influenced by commuting costs and accessibility, highlighting that variations in household income and preferences lead to diverse residential bid functions. Access to employment and economic opportunities fundamentally influences urban land-use patterns and residential locations. This underscores the necessity of integrating distance-dependent commuting costs into evaluations of spatial housing affordability (Hansen, 1959). Therefore, observed housing-cost gradients reflect the collective outcomes of varied household decisions, rather than a singular relationship applicable to all households. This distinction is crucial when employing spatial economic models in metropolitan areas with multiple employment centers and heterogeneous housing markets.

Classical theory typically anticipates a decrease in housing costs with increasing distance from a central point. However, this relationship is not necessarily linear or consistently decreasing throughout a large metropolitan area. Factors such as housing demand linked to secondary employment centers, regional amenities, and local economic conditions can result in nonlinear spatial patterns. Consequently, quadratic regression and flexible nonlinear models can effectively represent regional housing-cost gradients. In the context of the proposed affordability-zone framework, a convex shelter-cost function may delineate both inner and outer affordability boundaries, indicating locations where projected housing expenditures align with a specified household budget constraint.

## 2.3 Commuting Costs and Residential Location Decisions

Transportation expenditures constitute a significant aspect of spatial affordability. While housing costs tend to decrease with increased distance from metropolitan employment centers, automobile commuting expenses typically rise as travel distances extend. These expenses encompass fuel, maintenance, depreciation, and other costs sensitive to distance. Consequently, the commuting-cost function, denoted as $T(d)$, encapsulates the financial consequences of residential separation from employment opportunities and serves as a framework for assessing whether savings in housing costs offset the additional transportation expenditures.

Empirical research underscores the significance of housing and commuting trade-offs in residential location decisions. Carra et al. (2016) illustrate that commuting distances are influenced by household income and transportation costs, indicating that households with higher incomes may endure longer commutes. Similarly, Ahrens and Lyons (2021) observe that elevated rents in employment centers correlate with extended commuting times, aligning with the trend of households relocating to more distant residential areas due to housing market pressures. Zenou (2011) further elucidates the interdependence of transportation expenditures, housing markets, and residential migration through a theoretical framework that demonstrates how variations in commuting costs can affect migration incentives, urban land rents, wages, and employment. These interconnections support the notion that residential mobility is an economic adjustment to the interplay of housing, transportation, and labor-market conditions, rather than merely a reaction to housing expenditures. The affordability-zones model complements this view by delineating the spatial boundaries within which changes in these economic conditions may impact the geographical feasibility of residential locations. These findings substantiate the notion that residential distance is a result of a combined assessment of housing expenditures, transportation costs, and household financial resources.

The relationship between residential location and commuting behavior is influenced by factors beyond mere distance. Crane (2000) highlights the complexity of interactions between urban form and travel behavior, while Ewing and Cervero (2010) identify accessibility and built-environment characteristics as significant determinants of travel demand. Therefore, the financial implications of residential relocation are contingent not only on commuting distance but also on transportation mode, travel frequency, employment location, and accessibility. This distinction is crucial when interpreting changes in commuting patterns alongside residential migration, as outward relocation does not necessarily entail continued daily commuting to the original metropolitan employment center.

## 2.4 Integrating Housing, Transportation, and Household Income

The limitations inherent in housing-only affordability measures have led to the development of frameworks that integrate transportation expenditures into evaluations of household financial well-being. Coulombel (2018) illustrates that policies focusing solely on housing-cost burdens may incentivize lower-income households to relocate to peripheral areas, where increased transportation costs negate the expected savings on housing. Similarly, Guerra and Kirschen (2016) demonstrate that the inclusion of transportation expenditures can significantly alter the geographical assessment of housing affordability. These findings suggest that residential affordability should be assessed by considering the combined financial impacts of housing and mobility, rather than solely focusing on shelter expenditures.

Within an integrated spatial framework, household income functions as the financial constraint against which housing and transportation expenditures are evaluated. Let $I$ represent household income and $p$ the proportion allocated for these expenditures. A residential location is considered financially feasible when the associated expenditure function does not exceed $p*I$. For the combined costs of housing and commuting, this condition is expressed as $R(d) + T(d) \leq p*I$. This formulation extends traditional income-based affordability measurements by explicitly incorporating geographical distance into the household budget constraint. It also accounts for variations in household income, aligning with evidence that affordability differs across income distributions (Gan & Hill, 2009).

The boundaries of affordability are shaped by the interaction among housing costs, commuting expenses, and income levels. An increase in household income can expand the range of financially viable residential areas, whereas a rise in housing or transportation costs can restrict this range. In cases where housing costs display a convex spatial distribution, the model may identify both an inner and outer boundary of housing affordability. Furthermore, a specific commuting-cost constraint may establish the maximum allowable distance based on a predetermined transportation budget. However, the feasible region under a combined expenditure constraint is defined by the intersection of total housing and commuting costs with the relevant income threshold. These dynamics provide the theoretical basis for understanding affordability zones as spatially variable and sensitive to changing economic conditions.

## 2.5 Residential Mobility and Shifting Affordability Zones

Residential mobility introduces a behavioral aspect to the spatial affordability framework. According to urban economic theory, fluctuations in housing prices, transportation costs, and household income influence the relative appeal of residential areas. Increasing housing expenses in metropolitan centers may prompt households to explore adjacent communities, where reduced shelter costs might offset the increased distance from employment opportunities (Alonso, 1964; Ahrens & Lyons, 2021). Nevertheless, the geographical redistribution of households is also contingent upon local employment prospects, amenities, transportation accessibility, and household preferences. Recent advancements in the economics of internal migration underscore the interconnectedness of residential mobility, housing markets, and regional labour-market conditions (Jia et al., 2023). In this context, residential migration is viewed as an economic adjustment to geographically varied opportunities and constraints, rather than merely a reaction to housing costs. Empirical evidence from Melbourne further illustrates that spatial variations in housing prices and housing utility significantly affect metropolitan migration patterns. This finding reinforces the relationship between housing affordability and residential decentralization (Li et al., 2021). The delineation of conditions where zones of affordable shelter and commuting no longer coincide geographically supports the assertion that decreasing housing costs via residential relocation does not inherently lead to enhanced overall affordability (Litman, 2017). The proposed model further develops this argument by demonstrating how the interplay between income, shelter expenses, and commuting costs, which vary with distance, can limit or negate financially viable residential options. Therefore, residential decentralization may not constitute an economically feasible solution to escalating metropolitan housing costs across all income brackets. The proposed spatial affordability model enhances this body of literature by explicitly delineating the geographical boundaries within which shelter and commuting expenditures meet income-based affordability criteria. This model thus provides a framework for analyzing the financial constraints that influence residential mobility. Therefore, it is essential to differentiate between the economic viability of a residential location and the decision to relocate.

The distinction between migration and commuting is particularly pertinent when both phenomena are analyzed concurrently. An increase in outward migration does not inherently lead to a proportional rise in automobile commuting towards metropolitan areas, especially in contexts where employment opportunities are decentralized or the frequency of commuting varies. Consequently, residential mobility may modify the spatial distribution of housing demand without necessarily causing equivalent changes in daily travel patterns. By integrating migration indicators with models of housing costs and commuting, researchers can assess whether the observed redistribution of residences aligns with evolving affordability conditions. It is important to acknowledge that aggregate data on migration and commuting cannot independently determine causal relationships at the household level.

## 2.6 Significance and Contribution

Existing research has elucidated the interconnections among housing costs, geographical accessibility, commuting expenditures, household income, and residential mobility. Conventional affordability measures, however, predominantly focus on shelter expenditures. In contrast, spatial economic and migration models typically analyze residential location decisions by considering variations in housing prices, wages, amenities, and relocation costs. Although integrated housing–transportation approaches mitigate some limitations inherent in housing-only affordability measures (Coulombel, 2018; Guerra & Kirschen, 2016), there has been insufficient focus on how changes in these economic factors collectively redefine the geographical boundaries of residential affordability.

This study addresses the existing gap by formulating a spatial economic model that incorporates nonlinear housing-cost gradients, automobile commuting expenses, and household income constraints to determine the distances within which residential locations remain financially viable. In contrast to traditional migration models that elucidate residential location choices through economic and geographical factors, the proposed framework converts variations in housing costs, transportation expenses, and income into explicit spatial affordability boundaries. These boundaries serve as a foundation for analyzing how shifts in economic conditions may affect residential location decisions and subsequent migration patterns (Cun & Pesaran, 2022; Plantinga et al., 2013; So et al., 2001). The interrelationship between residential migration, urban growth, and commuting distances within Toronto's commuter shed highlights the necessity of simultaneously analyzing housing affordability and commuting costs when assessing residential decentralization (Axisa et al., 2012).

The study investigates housing and commuting costs from 2016 to 2021 in conjunction with residential migration from Toronto to adjacent communities, thereby advancing existing research on affordability and migration through the notion of shifting affordability zones. Its primary contribution lies in providing a spatially explicit framework for assessing how variations in housing costs, commuting expenses, and household income influence the geographical distribution of financially viable residential areas. Additionally, the framework formulates testable propositions regarding the relationship between evolving affordability boundaries and residential mobility, while differentiating economic feasibility from observed migration patterns.

## 3. Research Problem and Objectives

Although extensive research has been conducted on housing affordability and residential location decisions, there is a paucity of empirical studies examining the interaction between housing costs, commuting expenditures, household income, and residential mobility in shaping the spatial distribution of affordability. Specifically, it remains uncertain whether the savings in housing costs associated with increased distance from metropolitan employment centers adequately compensate for the additional commuting expenses, and how these trade-offs evolve over time. This study seeks to address this gap by developing a spatial economic framework to analyze the shifting affordability zones across Toronto and the surrounding southern Ontario communities from 2016 to 2021.

The primary aim of this study is to construct a spatial economic model that incorporates housing costs, commuting expenses, household income, and residential mobility. This model is employed to analyze the evolving affordability zones within Toronto and the adjacent southern Ontario communities from 2016 to 2021. The research specifically examines the spatial correlations between the distance from Toronto and residential property values, shelter costs, and housing-cost burdens. Additionally, it evaluates the extent to which savings on housing costs, due to increased residential distance, may be counterbalanced by rising commuting expenses. An income-adjusted affordability framework is formulated to evaluate the combined financial burden of housing and transportation, and to identify potential geographical thresholds where the economic benefits of reduced housing costs are negated.

The study utilizes both linear and nonlinear regression techniques to examine changes in spatial affordability patterns, identify potential turning points, and evaluate variations in housing and commuting costs over time. Additionally, it investigates migration flows from Toronto to surrounding communities, along with changes in commuting behavior, to explore their associations with residential decentralization and the spatial redistribution of housing demand. These objectives collectively aim to enhance an integrated understanding of metropolitan housing affordability by conceptualizing it as a dynamic spatial relationship influenced by housing-market conditions, transportation costs, income constraints, and residential mobility. The resulting framework is intended to contribute to urban economic research and inform regional housing and transportation policy by identifying how affordability zones may shift as metropolitan regions evolve.

## 4. Methodology

### 4.1 Research design

While Berry (2022) investigated alterations in spatial affordability and commuting distances from 2011 to 2016, this study broadens the temporal scope to include the intercensal period from 2016 to 2021. It maintains 2016 as a consistent temporal reference point and integrates updated census data along with further empirical analyses. The research utilized a quantitative, longitudinal comparative design to examine the interconnections between residential decentralization, housing affordability, commuting patterns, and migration from the Toronto Census Metropolitan Area (CMA) to adjacent communities in Ontario. The study focused on selected CMAs, census agglomerations (CAs), and municipalities located at various distances from Toronto, with particular emphasis on destinations within a 200 km radius of the metropolitan center. Data were sourced from publicly accessible Statistics Canada tables based on the 2016 and 2021 Censuses of Population. These data included metrics such as average dwelling values, average monthly shelter costs, the proportion of households spending 30% or more of their income on shelter, and the number of individuals commuting to Toronto as automobile drivers. To complement these census-derived metrics, annual origin–destination migration data for the periods 2016–2017 through 2020–2021 were obtained from Statistics Canada Table 17-10-0141-01, which details interprovincial and intraprovincial migrants by census metropolitan area and census agglomeration of origin and destination, based on 2016 boundaries. The distance from Toronto, measured in kilometers, was employed as the primary geographical explanatory variable. Changes in housing, commuting, and migration indicators were calculated as percentage differences between their respective initial and final observation periods. Geographic units were aligned across datasets wherever definitions allowed, and observations that were unavailable were excluded from analyses requiring those values, rather than being treated as zero.

The empirical analysis utilized descriptive statistics, correlation analysis, and ordinary least squares (OLS) regression to evaluate spatial variations in housing affordability, migration, and commuting behavior. Initially, linear regression models were employed to determine the direction, magnitude, and statistical significance of the relationships between distance and selected socioeconomic indicators. Subsequently, quadratic specifications were examined to assess whether these relationships exhibited curvature or diminishing marginal effects over geographical distances. The use of polynomial regression is warranted when theoretical considerations suggest that the relationship between an explanatory variable and an outcome may not adhere to strict linearity (Cohen et al., 2003).

Model performance was evaluated using several metrics, such as the coefficients of determination ($R^2$), adjusted $R^2$, regression coefficients, standard errors, 95% confidence intervals, and statistical significance tests, with a conventional threshold of $p < .05$ for statistical significance. Where applicable, nested-model F tests were utilized to determine whether nonlinear specifications significantly enhanced explanatory power compared to simpler linear models. Additional goodness-of-fit measures included the root mean squared error (RMSE). Migration analyses distinguished between absolute migrant counts and percentage changes in migration flows to account for variations in destination size. The results were interpreted as observational associations rather than causal effects, particularly due to potential disruptions caused by the pandemic during the 2021 census period, which may have independently influenced commuting and residential mobility, separate from housing affordability considerations.

## 5. Theoretical framework and model development

### 5.1 Affordability zones model framework

The theoretical framework presented herein builds upon the income-based commuting distance model originally developed by Berry (2022). The present study extends this framework through a more detailed examination of the comparative-static properties of spatial affordability boundaries and the economic conditions governing the existence, contraction, and elimination of geographically feasible residential alternatives. The affordability zones model demonstrates the interplay between shelter costs, automobile commuting expenditures, and household income in determining the geographical distribution of financially viable residential locations. In the diagram, the monthly shelter cost is depicted by the U-shaped curve $R(d)$, while the monthly driving (commuting) cost is represented by the upward-sloping curve $T(d)$, both indexed by distance $d$ from the center. The horizontal line $0.3*I$ serves as the conventional affordability benchmark, equating to 30 percent of household income $I$. When a curve exceeds $0.3*I$, that component alone consumes more than 30 percent of income, indicating component-specific affordability pressure.

Within the inner zone, from $d = 0$ to $d = d1$, the figure illustrates that shelter costs are high relative to income, $R(d) > 0.3*I$, whereas commuting costs remain relatively low. Consequently, affordability stress in this region is primarily driven by housing, as households incur higher shelter expenditures for proximity, resulting in a shelter-to-income share that surpasses 0.3, despite the modest driving share.

At the other extreme, when $d = d_2$ and beyond, shelter costs have increased such that $R(d) > 0.3*I$ (representing the outer arm of the U-shape), while driving costs are also elevated due to the increase in $T(d)$ with distance. In this outer zone, the diagram suggests a dual pressure mechanism: both the shelter and driving shares may be substantial, resulting in a significant combined claim on income, even if a household initially relocated outward with the expectation of housing savings. This scenario exemplifies how a housing-only affordability rule can be misleading, as a location may seem attractive based solely on shelter costs in certain contexts, yet become unaffordable once commuting expenses are considered.

Between $d_1$ and $d_3$, the diagram depicts a zone where shelter costs fall as distance increases while driving costs rise. Here, the key point is that the direction of affordability pressure shifts: housing becomes less burdensome as one moves outward, but transport begins to matter more. Because $d3$ is the minimum of $R(d)$, the interval $d_1$ to $d_3$ is the descending side of the shelter curve; it is typically the region where households can reduce the shelter-cost share below the $0.3*I$ benchmark, trading off higher commuting.

Finally, in the region from $d_3$ to $d_2$, shelter costs start to increase again (the rising outer arm of $R(d)$), while commuting costs continue increasing. This band is especially important: it captures the situation where transport burden may dominate first, and then approaching $d_2$ the household may face a renewed shelter-cost burden as well, pushing the combined budget share upward and potentially crossing affordability limits even if shelter costs remain below $0.3*I$ for part of the interval. Figure 1 illustrates the conceptual framework.

**Figure 1. Zones of affordability**

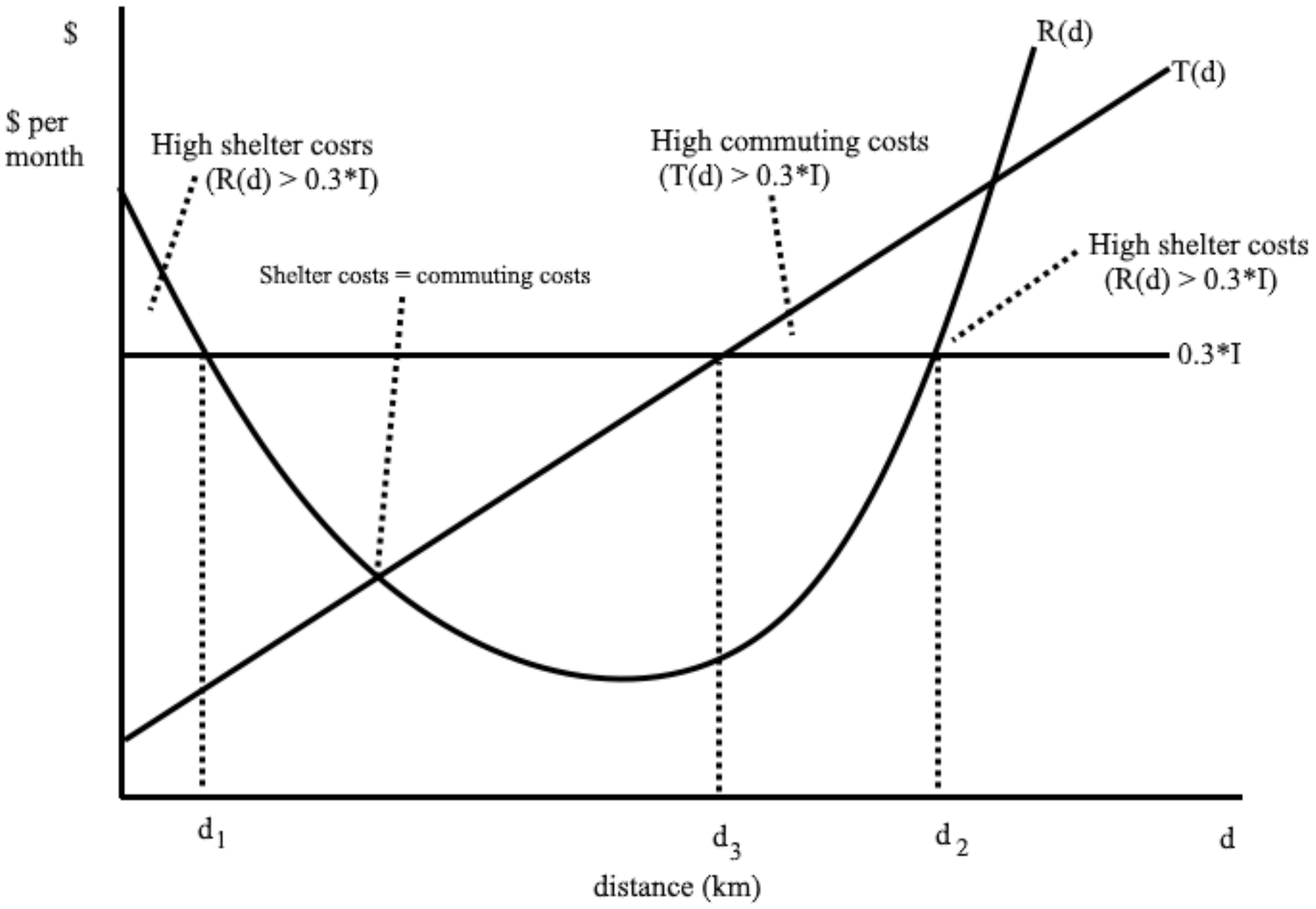

**Source: adapted from Berry (2022), Figure 1.**

## 5.2 Affordability zones model formalized

Let distance from the center be $d \geq 0$. Let monthly shelter cost be $R(d)$, monthly driving cost be $T(d)$, and monthly household income be $I > 0$. Let the conventional affordability share be $\alpha = 0.30$.

### Component shares

Define the shelter-cost share and driving-cost share of income as: $s(d) = \frac{R(d)}{I}, t(d) = \frac{T(d)}{I}$.

Define total location-related cost and its income share as: $C(d) = R(d) + T(d), c(d) = \frac{C(d)}{I} = \frac{R(d)+T(d)}{I}$.

### Zone characterizations

**Inner zone** $(0 \leq d \leq d_1)$ This is the “high shelter cost” region near the center: $R(d) > \alpha I$ and (typically) $T(d) < \alpha I$. Equivalently in shares: $s(d) > \alpha$ and (typically) $t(d) < \alpha$.

**Middle-left zone** $(d_1 \leq d \leq d_3)$ Shelter costs are falling toward their minimum and may lie below the benchmark: $R(d) \leq \alpha I$ and $\frac{\mathrm{d}R(d)}{\mathrm{d}d} < 0$, with commuting costs rising with distance: $\frac{\mathrm{d}T(d)}{\mathrm{d}d} > 0$.

**Middle-right zone** $(d_3 \leq d \leq d_2)$ Shelter costs rise after the minimum while commuting costs may become high: $\frac{\mathrm{d}R(d)}{\mathrm{d}d} > 0$ and (for some $d$ in this interval) $T(d) > \alpha I$.

**Outer zone** $(d \geq d_2)$ Shelter costs are again high, and commuting costs are high because distance is large: $R(d) > \alpha I$ and $T(d)$ is increasing in $d$.

## 5.3 Effects of shelter cost shifts on zone boundaries

Figure 2 demonstrates the impact of variations in shelter costs on the spatial boundaries determined by the housing–commuting cost trade-off. The functions and depict shelter costs relative to the distance from Toronto at times and , respectively, while represents commuting costs, which escalate with distance. Initially, at , the shelter-cost schedule intersects with the commuting-cost schedule. An increase in shelter costs to results in a shift in this cost equilibrium, moving the intersection point outward to . Consequently, the transition from to signifies an extension of the distance over which elevated commuting costs can be counterbalanced by the relative advantage of lower shelter costs when residing farther from Toronto.

The marker signifies a more remote spatial threshold beyond , where the escalating burden of commuting costs becomes increasingly significant compared to potential savings in shelter costs. The three distance markers thus illustrate how variations in housing costs can modify the spatial extent of economically viable residential locations: as the shelter-cost schedule rises from to , the pertinent cost-equilibrium boundary shifts from toward , while denotes the more distant limit where additional commuting costs increasingly restrict further outward expansion. Conceptually, the figure illustrates that rising shelter costs can extend the residential search outward, yet this expansion is constrained by the increasing transportation costs associated with distance.

**Figure 2. Effect of shelter cost increases on affordability zone boundaries.**

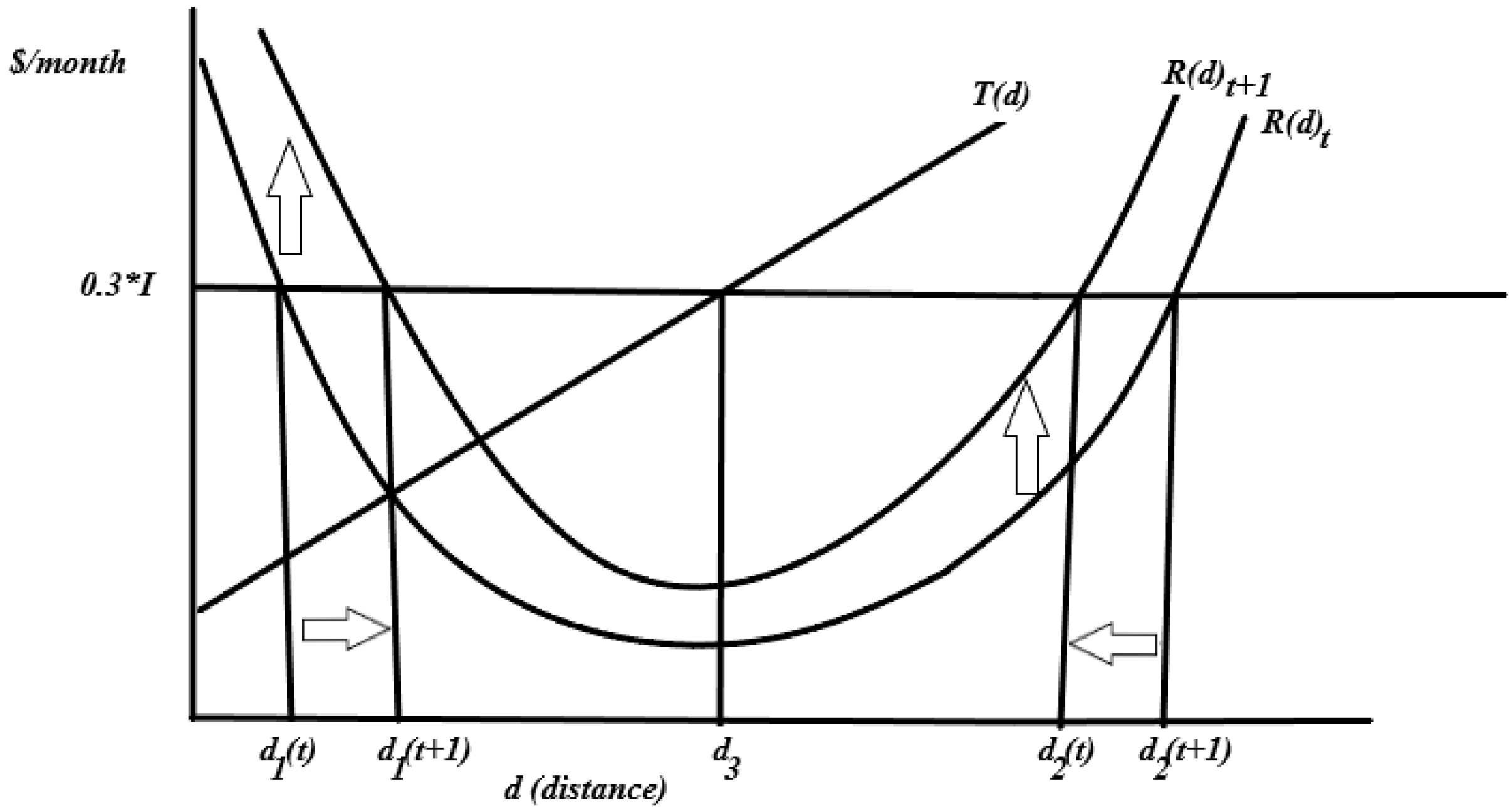

## 5.4 Effect of car commuting cost shifts on zone boundaries

Figure 3 illustrates how an increase in automobile commuting costs can alter the spatial boundary of economically feasible commuting while shelter costs are held constant, ceteris paribus. The function $T(d)_t$ represents commuting costs at time $t$, which increase with distance, whereas $T(d)_{t+1}$ represents an upward shift in those costs at time $t+1$. The shelter-cost function, $R(d)$, remains unchanged. The horizontal $0.3I$ line represents a fixed affordability threshold. At time $t$, commuting costs reach this threshold at $d_3(t)$. Following the upward shift in commuting costs, the same threshold is reached at the shorter distance $d_3(t+1)$. Thus, $d_3$ shifts inward from $d_3(t)$ to $d_3(t+1)$.

This inward movement has an important spatial implication. Although lower shelter costs may make more distant locations attractive, an increase in commuting costs reduces the distance over which those locations remain financially feasible for households commuting to Toronto. The interval between $d_3(t+1)$ and $d_3(t)$ therefore represents a contraction of the feasible commuter zone attributable specifically to higher transportation costs, since $R(d)$ is held constant. In this framework, rising commuting costs can partially offset the housing-cost advantages associated with peripheral locations and constrain further residential decentralization. More broadly, the shift from $d_3(t)$ to $d_3(t+1)$ demonstrates that the geographic extent of a metropolitan commuter shed is sensitive not only to the spatial distribution of shelter costs but also to changes in the cost of accessing the metropolitan employment centre

**Figure 3. Effect of car commuting cost shifts on zone boundaries**

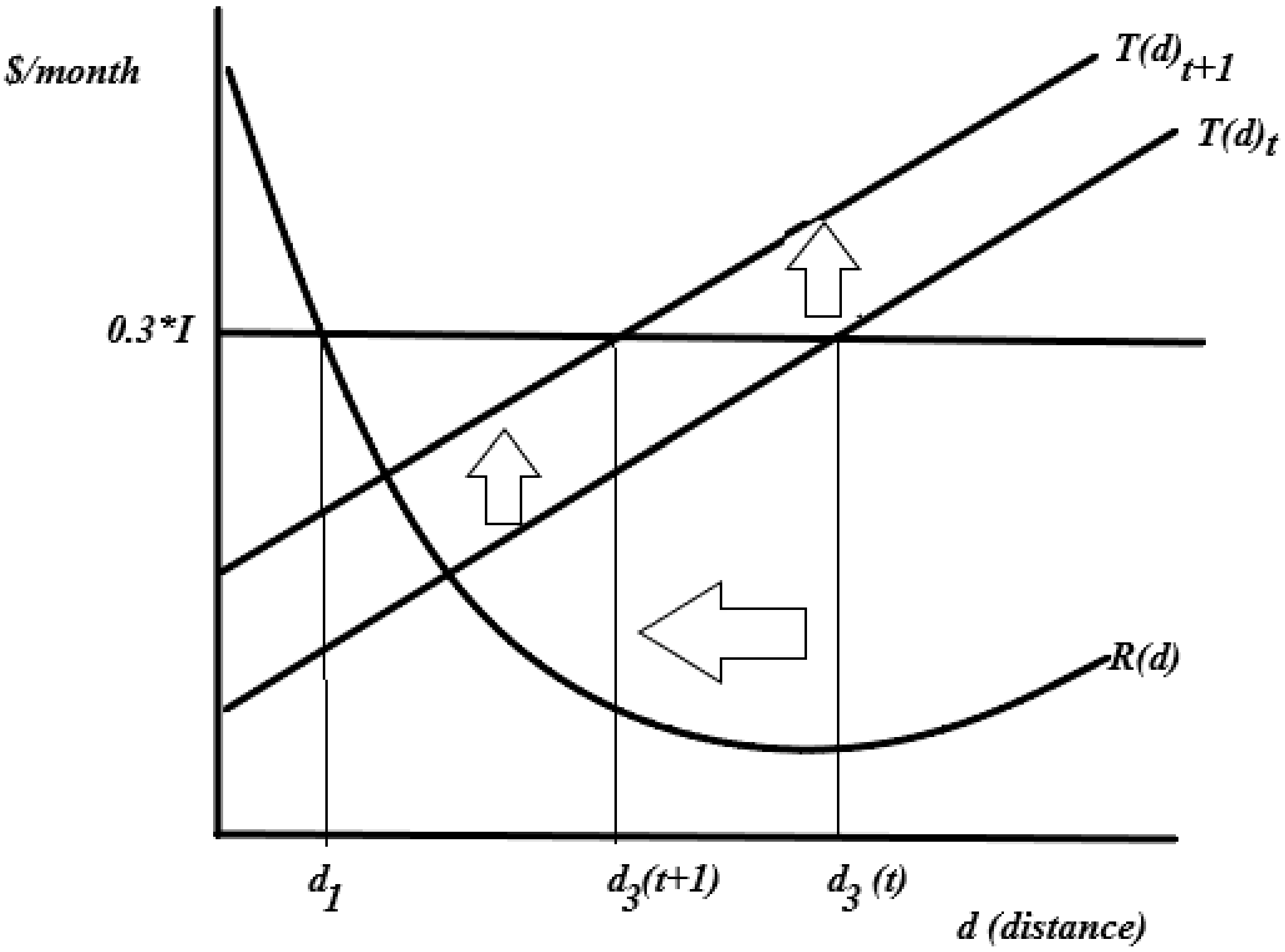

## 5.5 Effects of changes in household income on zone boundaries

Figure 4 illustrates how an increase in household income alters the spatial boundaries of housing and commuting affordability when the underlying shelter-cost function, $R(d)$, and automobile commuting-cost function, $T(d)$, are held constant. An increase in income from $I_t$ to $I_{t+1}$ raises the affordable expenditure threshold from $0.3I_t$ to $0.3I_{t+1}$. Because the shelter-cost function is U-shaped, the higher affordability threshold expands the range of locations at which shelter costs remain within 30% of household income. The inner housing-affordability boundary therefore shifts inward from $d_1(t)$ to $d_1(t+1)$, while the outer boundary shifts outward from $d_2(t)$ to $d_2(t+1)$. Collectively, these movements expand the spatial range within which housing meets the assumed affordability criterion. Consequently, higher income enhances access to relatively expensive locations, both nearer to the metropolitan core and at the periphery of the regional housing market.

The effect on commuting affordability is represented by $d_3$, where the upward-sloping commuting-cost function intersects the income-based affordability threshold. As income rises, this intersection shifts outward from $d_3(t)$ to $d_3(t+1)$, indicating that a household can absorb the automobile commuting costs associated with a greater residential distance. The outward movement of $d_3$ consequently expands the financially feasible commuter shed. Considered jointly, the shifts in $d_1$, $d_2$, and $d_3$ demonstrate that higher household income relaxes both housing and transportation budget constraints: it expands the range of affordable residential locations and increases the distance over which commuting remains financially feasible. Importantly, the figure represents a comparative-static effect of income: it identifies how the affordability boundaries change *ceteris paribus*, rather than implying that higher-income households will necessarily relocate farther from the employment centre.

**Figure 4. Effects of changes in household income on zone boundaries.**

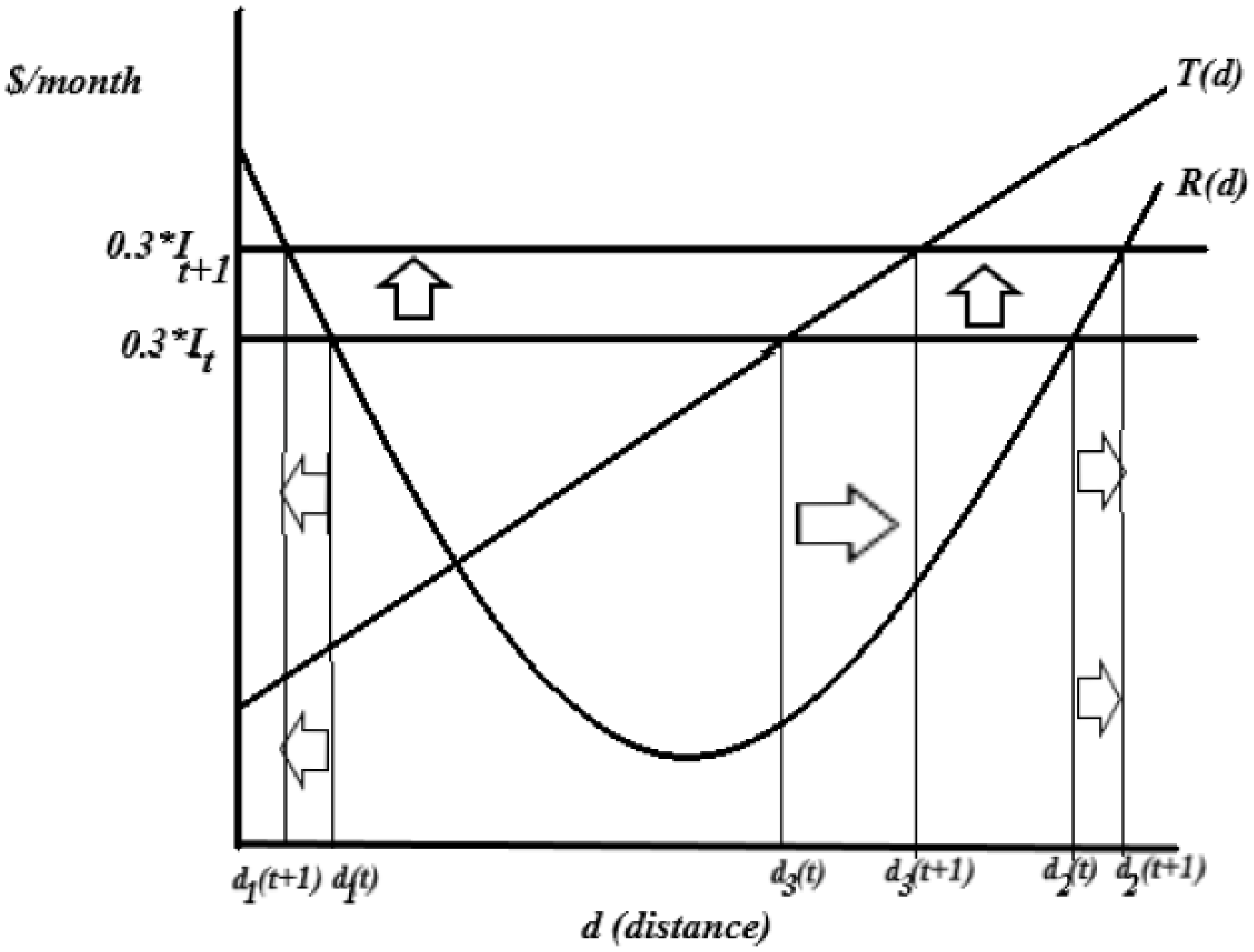

# 6. Results

The sample data were analyzed.

## 6.1. Dataset

Table 1 illustrates the dataset, highlighting significant spatial variation in shelter costs, commuting activity, and housing affordability across 23 communities situated between 20 and 191 km from Toronto. Between 2016 and 2021, average monthly shelter costs rose in every community, albeit with considerable variation in the extent of these increases. The Toronto CMA exhibited the highest average monthly shelter costs in both 2016 ($1,755) and 2021 ($1,948), while Norfolk reported the lowest costs in 2016 ($1,061), and Owen Sound recorded the lowest in 2021 ($1,124). The most substantial absolute increase was observed in Collingwood, where monthly shelter costs rose by $249 (19.8%), followed by Brantford ($230; 19.8%) and Oshawa ($214; 13.8%). In contrast, Owen Sound experienced the smallest increase, at $35 (3.2%). Overall, the geographic distribution of shelter costs suggests a general decline with increasing distance from Toronto; however, significant differences among similarly situated communities indicate that distance alone does not fully explain the spatial variations in housing expenditures.

Housing affordability pressures intensified across most communities, as evidenced by the increase in the percentage of households spending 30% or more of their income on shelter in 22 out of 23 communities between 2016 and 2021. The Toronto CMA reported the highest proportion in 2016 at 26.7%, maintaining a high level in 2021 at 30.5%. In 2021, Orillia and Collingwood also demonstrated relatively high housing-cost burdens, at 26.7% and 26.5%, respectively. The most significant percentage-point increase was observed in Woodstock, where the proportion rose from 12.5% to 21.6%, an increase of 9.1 percentage points. This was followed by London CMA with an increase of 8.1 percentage points, and Kitchener–Cambridge–Waterloo CMA and Orillia, both with increases of 7.8 percentage points. Conversely, Ingersoll was the only community to experience a decline, from 12.4% to 11.0%, a decrease of 1.4 percentage points, and it also recorded the lowest proportion in 2021. These findings indicate that rising shelter expenditures were associated with increasingly widespread affordability pressures, although the extent of these pressures varied significantly across communities.

Between 2016 and 2021, the estimated monthly expenditures for automobile commuting were determined by multiplying the round-trip distance to Toronto by 20 working days per month and the per-kilometre total driving cost as reported by the National Joint Council of Canada. These expenditures increased uniformly by 4.40% across all geographical centres. The larger absolute increases in expenditure at more distant locations may partially negate the shelter-cost benefits of peripheral communities, thereby limiting the geographical range of residential affordability, assuming constant income levels.

Variations in lone-driver commuting demonstrated significantly greater diversity compared to changes in shelter costs. The Toronto CMA reported the highest number of lone-driver commuters in both census years, with a decrease from 1,274,835 in 2016 to 921,960 in 2021, representing a reduction of 352,875 commuters (27.7%). Notable declines were also recorded in London CMA (−48.6%), Midland (−42.9%), Norfolk (−38.0%), and Hamilton CMA (−35.3%). In contrast, several smaller communities experienced substantial percentage increases, notably Belleville–Quinte West CMA (+1,100%), Ingersoll (+750%), and Stratford (+220%). However, these disproportionately large percentage changes resulted from very small initial commuter populations and should not be equated with significant absolute increases. For instance, Belleville–Quinte West increased from 35 to 420 commuters, whereas Toronto experienced a reduction exceeding 350,000. The simultaneous occurrence of rising shelter costs and declining lone-driver commuting in numerous communities indicates that changes in commuting behavior cannot be solely attributed to housing expenses or geographic distance. Modifications in employment arrangements and commuting frequency during the COVID-19 pandemic may have influenced these patterns, although the available data do not allow for the isolation of their effects.

The annual migration data for 18 communities reveal a general upward trend in reported migration activity towards the end of the observation period. The Kitchener–Cambridge–Waterloo CMA consistently recorded the highest annual migration counts, increasing from 7,994 in 2016–2017 to 10,298 in 2020–2021, representing a 28.8% increase. Barrie CMA experienced an increase from 7,479 to 9,184, a 22.8% rise, while St. Catharines–Niagara CMA saw an increase from 4,731 to 6,681, marking a 41.2% rise. Notably, Belleville–Quinte West CMA (+68.3%), Ingersoll (+58.7%), Woodstock (+54.5%), and Collingwood (+51.2%) exhibited particularly significant proportional increases. Conversely, Port Hope (−16.6%) and Cobourg (−5.0%) were the only communities reporting lower annual migration counts in the final period compared to the initial period. Among the 18 communities, 16 experienced increases, indicating a widespread rise in reported migration activity despite considerable variation in commuting changes. Within the affordability-zones framework, these patterns align with the possibility that residential mobility and commuting behavior respond differently to spatial housing and transportation constraints. However, the migration figures do not specify Toronto as the origin of these movements, and the observed trends should thus, be interpreted as descriptive evidence of changing migration activity rather than direct confirmation of outward migration from Toronto.

The data suggest that while increases in shelter costs and housing-cost burdens were prevalent, variations in commuting and migration were notably more diverse. These findings highlight the necessity of jointly analyzing shelter costs, transportation expenditures, and household income, as advocated by the affordability-zones model, rather than presuming that changes in housing expenditures alone account for residential mobility or commuting behavior.

**Table 1. Dataset**

| | | | | | | | | Migration from Toronto to centres | | | | |
|---|---|---|---|---|---|---|---|---|---|---|---|---|
| Distance to Toronto (km) | Centre | 2016 Average Shelter Cost | 2021 Average Shelter Cost | 2016 car commuters driver alone | 2021 car commuters driver alone | 2016 car commuting cost (*) | 2021 car commuting cost (*) | 2016-2017 | 2017-2018 | 2018-2019 | 2019-2020 | 2020-2021 |
| 20 | Toronto CMA | 1755 | 1948 | 1274835 | 921960 | 400 | 417.6 | - | - | - | - | - |
| 60 | Oshawa CMA | 1552 | 1766 | 45770 | 35025 | 1200 | 1252.8 | - | - | - | - | - |
| 68 | Hamilton CMA | 1422 | 1582 | 48185 | 31170 | 1360 | 1419.84 | - | - | - | - | - |
| 93 | Guelph CMA | 1479 | 1620 | 6945 | 5435 | 1860 | 1941.84 | 3556 | 3477 | 3196 | 3958 | 4261 |
| 103 | Brantford CMA | 1162 | 1392 | 1860 | 1690 | 2060 | 2150.64 | - | - | - | - | - |
| 106.1 | Port Hope | 1243 | 1384 | 565 | 515 | 2122 | 2215.368 | 296 | 229 | 196 | 227 | 247 |
| 106.4 | Centre Wellington | 1385 | 1534 | 840 | 895 | 2128 | 2221.632 | 506 | 696 | 458 | 558 | 648 |
| 107 | Kitchener-Cambridge-Waterloo CMA | 1381 | 1526 | 9145 | 7185 | 2140 | 2234.16 | 7994 | 8103 | 7489 | 9016 | 10298 |
| 112 | St. Catharines- | 1153 | 1294 | 4165 | 3375 | 2240 | 2338.56 | 4731 | 4510 | 4319 | 5154 | 6681 |
| | Niagara CMA | | | | | | | | | | | |
| 113 | Barrie CMA | 1521 | 1714 | 18350 | 15295 | 2260 | 2359.44 | 7479 | 6647 | 6751 | 7959 | 9184 |
| 117.1 | Cobourg | 1189 | 1308 | 330 | 280 | 2342 | 2445.048 | 338 | 313 | 230 | 257 | 321 |
| 124.9 | Kawartha Lakes | 1150 | 1358 | 2790 | 2600 | 2498 | 2607.912 | 1326 | 1308 | 1140 | 1277 | 1343 |
| 130.1 | Orillia | 1174 | 1314 | 390 | 440 | 2602 | 2716.488 | 506 | 450 | 489 | 553 | 649 |
| 138 | Peterborough CMA | 1202 | 1294 | 1130 | 1205 | 2760 | 2881.44 | 1266 | 1282 | 1208 | 1350 | 1577 |
| 143.2 | Woodstock | 1193 | 1358 | 230 | 380 | 2864 | 2990.016 | 607 | 654 | 631 | 799 | 938 |
| 145.7 | Midland | 1115 | 1196 | 385 | 220 | 2914 | 3042.216 | 549 | 541 | 415 | 524 | 610 |
| 147.4 | Collingwood | 1255 | 1504 | 400 | 420 | 2948 | 3077.712 | 594 | 666 | 713 | 823 | 898 |
| 149.9 | Stratford | 1162 | 1249 | 25 | 80 | 2998 | 3129.912 | 247 | 332 | 271 | 314 | 274 |
| 156 | Ingersoll | 1232 | 1324 | 10 | 85 | 3120 | 3257.28 | 92 | 181 | 96 | 94 | 146 |
| 158.2 | Norfolk | 1061 | 1154 | 395 | 245 | 3164 | 3303.216 | 340 | 396 | 312 | 398 | 429 |
| 189 | Belleville - Quinte West CMA | 1127 | 1198 | 35 | 420 | 3780 | 3946.32 | 794 | 877 | 830 | 951 | 1336 |
| 190.1 | Owen Sound | 1089 | 1124 | 205 | 165 | 3802 | 3969.288 | 243 | 281 | 290 | 259 | 281 |
| 191 | London CMA | 1219 | 1336 | 2090 | 1075 | 3820 | 3988.08 | - | - | - | - | - |

Sources: Statistics Canada, 2016, 2021, 2023; National Joint Council, 2015, 2020.

Note: *: car commuting costs were estimated by multiplying the one-way distance to Toronto by 2 and then by 20 working days per month using total per-kilometre driving cost per National Joint Council of Canada estimates from 2016 and 2021, respectively.

## 6.2 Normality testing

Table 2 presents the descriptive statistics for the sample, highlighting significant geographical variation in housing expenditures, automobile commuting, and residential migration across the 23 centres. The analysis reveals that average monthly shelter costs rose from $1,270.48 ($SD$ = $175.00) in 2016 to $1,412.04 ($SD$ = $207.76) in 2021, marking an increase of approximately 11.1%. From 2016 to 2021, there was a 4.40% increase in estimated monthly automobile commuting expenditures across all geographical centers. This estimation is based on the National Joint Council of Canada's calculated total per-kilometre vehicle operating costs, assuming round-trip travel to Toronto over 20 working days each month. Automobile commuting counts showed considerable dispersion, with mean counts of 61,698.91 in 2016 and 44,789.57 in 2021, in contrast to significantly lower medians of 840 and 895, respectively. This disparity is primarily attributable to Toronto's substantially larger commuting population. Annual migration figures also demonstrated substantial variation, with mean reported migration rising from 1,748.00 in 2016–2017 to 2,228.94 in 2020–2021. However, these averages pertain to the 18 centres with available data rather than all geographical areas included in the study.

**Table 2. Descriptive statistics and normality tests**

| Variable | n | Mean | Minimum | Maximum | Median | SD |
|---|---|---|---|---|---|---|
| Distance to Toronto (km) | 23.00 | 124.74 | 20.00 | 191.00 | 124.90 | 41.69 |
| 2016 shelter cost ($) | 23.00 | 1,270.48 | 1,061.00 | 1,755.00 | 1,202.00 | 175.00 |
| 2021 shelter cost ($) | 23.00 | 1,412.04 | 1,124.00 | 1,948.00 | 1,358.00 | 207.76 |
| 2016 car commuters | 23.00 | 61,698.91 | 10.00 | 1,274,835.00 | 840.00 | 264,795.83 |
| 2021 car commuters | 23.00 | 44,789.57 | 80.00 | 921,960.00 | 895.00 | 191,454.82 |
| 2016 commuting cost ($) | 23.00 | 2494.67 | 400.00 | 3820.00 | 2498.00 | 833.81 |
| 2021 commuting cost ($) | 23.00 | 2604.64 | 417.60 | 3988.08 | 2607.91 | 870.49 |
| Migration 2016–2017 | 18.00 | 1,748.00 | 92.00 | 7,994.00 | 571.50 | 2,495.17 |
| Migration 2017–2018 | 18.00 | 1,719.06 | 181.00 | 8,103.00 | 660.00 | 2,371.17 |
| Migration 2018–2019 | 18.00 | 1,613.00 | 96.00 | 7,489.00 | 560.00 | 2,288.44 |
| Migration 2019–2020 | 18.00 | 1,915.06 | 94.00 | 9,016.00 | 678.50 | 2,742.53 |
| Migration 2020–2021 | 18.00 | 2,228.94 | 146.00 | 10,298.00 | 773.50 | 3,192.43 |

Note: SD = sample standard deviation; SE = standard error of mean. Missing migration observations excluded. Normality tests concern marginal variable distributions, not regression residuals.

The Shapiro–Wilk tests revealed that the distance from Toronto did not significantly deviate from a normal distribution, $W(23) = .959$, $p = .435$. Similarly, the distributions of 2021 shelter costs, $W(23) = .928$, $p = .098$, and 2021 housing-cost burden, $W(23) = .961$, $p = .478$, did not show statistically significant deviations from normality. Conversely, significant deviations were observed for 2016 shelter costs, $W(23) = .868$, $p = .006$, and 2016 housing-cost burden, $W(23) = .869$, $p = .006$. The Shapiro–Wilk tests indicated no statistically significant deviations from normality in the estimated monthly automobile commuting costs for both 2016 and 2021 ($W = .959$, $p = .435$ for both years), suggesting that the distributions conformed to normality. Automobile commuting counts exhibited strong non-normality in both 2016 and 2021, with $W(23) = .243$, $p < .001$ for each year. Additionally, all five annual migration distributions significantly deviated from normality, with Shapiro–Wilk statistics ranging from .654 to .667 (all $p$s $< .001$). These results indicate considerable distributional heterogeneity, particularly in commuting and migration counts, which are significantly affected by variations in the population sizes of the geographical centres.

The distributional characteristics of the variables observed in this study offer valuable insights into the geographical and socioeconomic heterogeneity of the area under investigation. These insights are crucial for the selection and interpretation of regression models. Notably, ordinary least squares (OLS) regression does not necessitate that the marginal distributions of explanatory or dependent variables be normally distributed, as the normality assumption for statistical inference applies to the conditional distribution of model errors. The positive skewness in commuting and migration counts partially reflects variations in population size and economic activity across geographical centers, particularly highlighting the prominence of Toronto and other large metropolitan areas. These characteristics align with the regional economic context of the study, justifying the use of complementary diagnostic and robustness procedures.

Within the spatial affordability framework, the distributional characteristics of the variables enable an analytical approach that accommodates both linear and nonlinear relationships. Specifically, the use of quadratic regression offers a theoretically sound method for capturing the diminishing marginal reductions in shelter costs as distance from Toronto increases, while also facilitating the estimation of economically significant spatial affordability boundaries. Given the relatively modest sample size, employing parsimonious regression specifications strikes an appropriate balance between explanatory power, theoretical consistency, and model complexity. Complementary residual diagnostics and bootstrap analyses further enhance the evaluation of model stability and statistical inference. Together, these methodological considerations reinforce the empirical foundation of the proposed spatial economic model and provide opportunities for future research to expand its application through larger datasets and alternative estimation techniques.

## 6.3 Shelter Cost modeling

Table 3 presents the results of the quadratic regression analysis, which indicate a statistically significant nonlinear relationship between the distance from Toronto and average monthly shelter costs for both census years. The 2016 model was statistically significant, $F(2, 30) = 42.67$, $p < .001$, accounting for 74.0% of the variance in average shelter costs ($R^2 = .740$, adjusted $R^2 = .723$). Similarly, the 2021 model demonstrated statistical significance, $F(2, 30) = 46.95$, $p < .001$, explaining 75.8% of the variance ($R^2 = .758$, adjusted $R^2 = .742$). In both 2016 and 2021, the linear distance coefficient was negative and statistically significant, with values of $B = -8.221$, $SE = 1.805$, $t(30) = -4.56$, $p < .001$, and $B = -8.375$, $SE = 2.033$, $t(30) = -4.12$, $p < .001$, respectively. Conversely, the quadratic distance coefficient was positive and statistically significant in both years, with 2016 values of $B = 0.020$, $SE = 0.007$, $t(30) = 2.74$, $p = .010$, and 2021 values of $B = 0.018$, $SE = 0.008$, $t(30) = 2.16$, $p = .039$. These coefficients collectively suggest a convex spatial shelter-cost function, indicating that average shelter costs decrease with increasing distance from Toronto, albeit at a decreasing rate. Although the positive quadratic coefficients imply the existence of theoretical minimum shelter-cost points, these turning points lie beyond the observed geographical range and should be interpreted with caution.

A comparison of the two census years reveals a modest improvement in explanatory power, as indicated by an increase in the coefficient of determination from 0.740 to 0.758. Nevertheless, the root mean square error (RMSE) increased from $85.54 in 2016 to $96.40 in 2021, and the residual standard error rose from $89.72 to $101.10. This suggests greater absolute variability in shelter costs around the estimated regression function in 2021. The estimated intercept also increased from $1,948.88 to $2,141.89, reflecting a nominal rise of approximately 9.90% in the model-implied shelter cost at zero distance. Although these differences are descriptive and have not been subjected to a formal between-year significance test, the persistence of statistically significant linear and quadratic coefficients supports the application of a nonlinear shelter-cost function within the proposed affordability-zones framework. Economically, the diminishing rate of shelter-cost reduction indicates that relocating progressively farther from Toronto results in increasingly smaller marginal shelter-cost savings, potentially limiting the financial benefits of residential relocation when commuting expenses rise with distance. Furthermore, the presence of a theoretical minimum shelter cost suggests that households and individuals below a critical income threshold may be unable to achieve shelter affordability solely through geographical relocation. This finding provides a crucial theoretical basis for examining income-dependent affordability boundaries and the spatial constraints faced by lower-income households and individuals.

**Table 3. Quadratic regressions of 2016 and 2021 average shelter costs**

| Statistic | 2016 Average Shelter Cost (Quadratic) | 2021 Average Shelter Cost (Quadratic) |
| --- | --- | --- |
| Constant, B | 1948.877 | 2141.894 |
| SE (constant) | 107.560 | 121.204 |
| t (constant) | 18.119 | 17.672 |
| p (constant) | < .001 | < .001 |
| Distance, B | -8.221 | -8.375 |
| SE (distance) | 1.805 | 2.033 |
| t (distance) | -4.556 | -4.119 |
| p (distance) | < .001 | < .001 |
| $Distance^2$, B | 0.020 | 0.018 |
| SE ($Distance^2$) | 0.007 | 0.008 |
| t ($Distance^2$) | 2.740 | 2.157 |
| p ($Distance^2$) | .010 | .039 |
| F | 42.665 | 46.947 |
| Model p | < .001 | < .001 |
| $R^2$ | 0.740 | 0.758 |
| Adjusted $R^2$ | 0.723 | 0.742 |
| RMSE ($/month) | 85.543 | 96.395 |
| Residual SE | 89.719 | 101.099 |
| AIC | 393.286 | 401.168 |
| BIC | 397.775 | 405.657 |
| RSS | 241483.169 | 306632.950 |
| N | 33.000 | 33.000 |

## 6.4 Changes in shelter and driving costs in Toronto area

Figure 5 depicts the spatial relationships among monthly shelter costs, automobile commuting costs, and household income-based affordability thresholds across 33 communities situated between 20 and 191 km from Toronto. The figure presents observed shelter and commuting expenditures for the years 2016 and 2021, along with quadratic regression curves for shelter costs and linear cost functions for automobile commuting. Five horizontal reference lines represent 30% of monthly household income for annual incomes ranging from $50,000 to $90,000. In alignment with the proposed affordability-zones model, the figure illustrates that shelter, and commuting expenditures exhibit contrasting relationships with distance from the metropolitan center. Monthly shelter costs generally decrease as the distance from Toronto increases, whereas automobile commuting costs increase linearly with distance. The quadratic shelter-cost functions capture the nonlinear spatial gradient identified in the regression analyses, with statistically significant models in both 2016, $F(2, 30) = 42.67$, $p < .001$, $R^2 = .740$, and 2021, $F(2, 30) = 46.95$, $p < .001$, $R^2 = .758$. Although the positive quadratic coefficients indicate convexity, the estimated turning points occur beyond the observed distance range, suggesting that the empirical relationship is characterized primarily by declining shelter costs at a diminishing rate rather than an observed increase in shelter costs at greater distances. The 2021 shelter-cost curve consistently lies above its 2016 counterpart, indicating an upward shift in estimated shelter expenditures across the study area. In contrast, the automobile commuting-cost functions increase from $20.00 per kilometer of distance in 2016 to $20.88 in 2021, reflecting a 4.4% increase in the assumed distance-related commuting-cost rate. Collectively, these relationships demonstrate that the financial advantages associated with lower shelter expenditures at greater distances must be weighed against the progressively higher transportation costs required to maintain access to employment in Toronto.

The intersections of estimated cost functions with horizontal income-based thresholds constitute the primary spatial interpretation of the affordability-zones model. Specifically, the intersection of the descending shelter-cost function with a given affordability threshold delineates the inner shelter-affordability boundary, denoted as $d_1$, while the intersection of the automobile commuting-cost function with the same threshold defines the commuting-affordability boundary, $d_2$. These boundaries systematically vary with household income and across the two census periods. For instance, at an annual household income of $60,000, the shelter-affordability boundary extended outward from approximately 64.82 km in 2016 to 96.27 km in 2021, indicating that increased shelter costs necessitated a greater minimum distance for estimated shelter expenditures to remain below 30% of monthly income. Concurrently, the commuting-affordability boundary contracted from 75.00 km to 71.84 km, reflecting rising automobile commuting costs. Consequently, the interval where both expenditures individually met the specified income-based thresholds vanished for this income group between 2016 and 2021. A similar trend is observed for households earning $50,000 annually, where the shelter-affordability boundary expanded from 120.05 km to 162.16 km, while the commuting boundary decreased from 62.50 km to 59.87 km. In contrast, households earning $70,000 maintained a geographically feasible interval under the component-specific criteria, although its width reduced from approximately 61.67 km in 2016 to 31.13 km in 2021. These findings demonstrate how increasing shelter and commuting expenditures can simultaneously restrict the geographic range of residential locations that meet specified affordability criteria, with particularly restrictive effects on lower-income households.

From a theoretical standpoint, Figure 5 empirically illustrates the spatial trade-offs inherent in the affordability-zones model and its connection to traditional urban economic theory. In alignment with the bid-rent framework, households encounter a trade-off between the financial benefits of proximity to metropolitan employment opportunities and the potential for reduced shelter expenditures in more remote communities. The incorporation of automobile commuting costs further elaborates this relationship by acknowledging that reductions in shelter expenditures may be counterbalanced by increased transportation costs. Household income imposes an additional constraint, influencing the locations where these expenditures surpass or remain below specified proportions of available resources. The contrasting shifts in the shelter- and commuting-affordability boundaries between 2016 and 2021 illustrate the model's comparative-static properties: increases in shelter costs tend to push $d_1$ outward, while increases in commuting costs pull $d_2$ inward. Conversely, higher household incomes generally draw $d_1$ inward and push $d_2$ outward, thereby expanding the range of financially viable residential locations. These relationships imply that metropolitan housing pressures may prompt households to consider more distant residential locations, while simultaneously increasing the financial burden of maintaining access to central employment opportunities. Nonetheless, the boundaries represent estimated economic constraints rather than observed residential decisions and should thus be interpreted as potential influences on residential mobility rather than direct evidence of migration.

**Figure 5. Spatial Relationships Among Shelter Costs, Automobile Commuting Costs, and Household Income-Based Affordability Thresholds in the Toronto Region, 2016 and 2021**

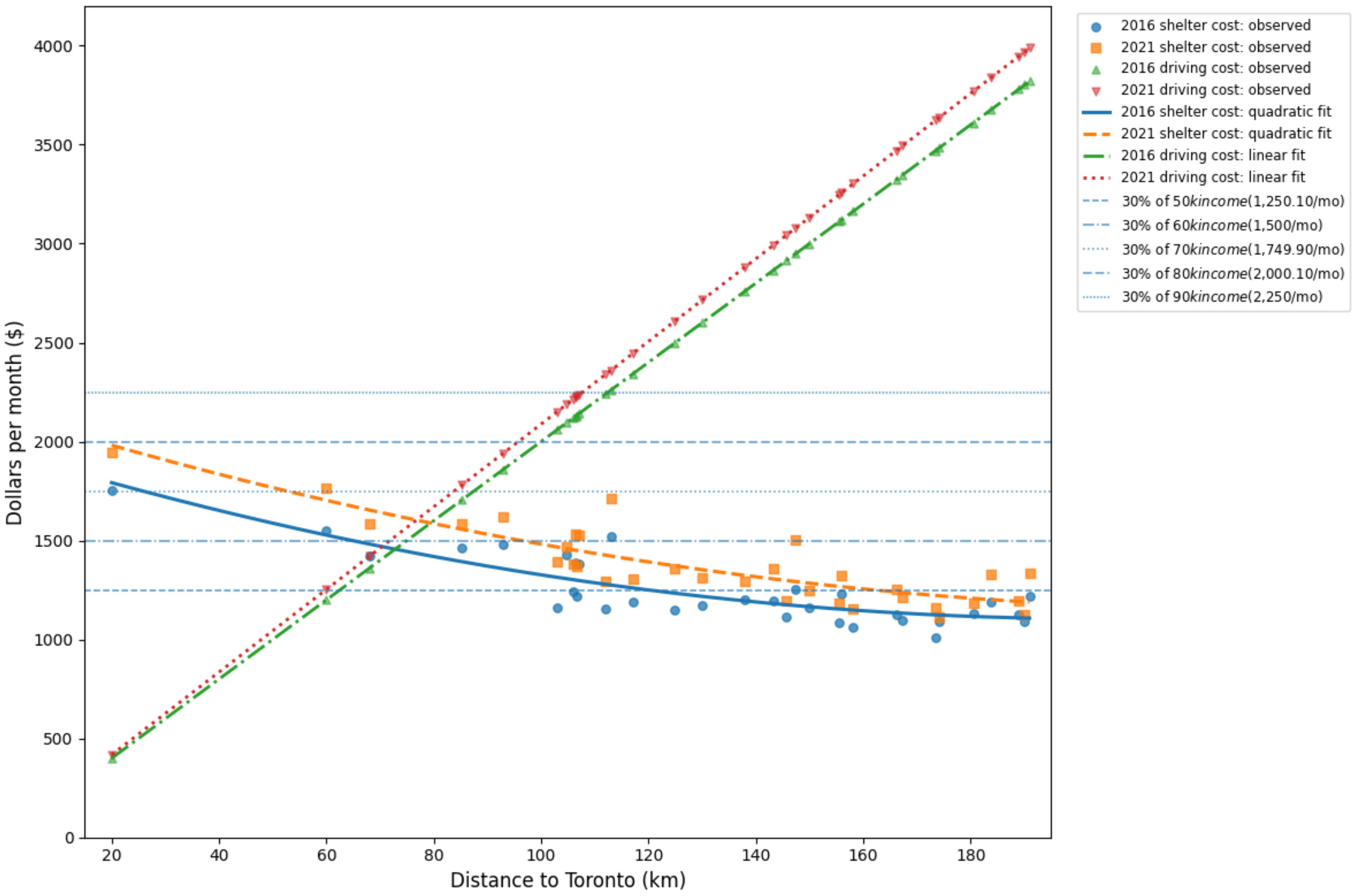

## 6.5 Affordability zone limits

The estimated affordability boundaries outlined in Table 4 illustrate a distinct interaction among household income, shelter costs, commuting costs, and proximity to Toronto. The inner zone shelter-cost boundary, denoted as $d_1$, shifted progressively closer to Toronto as household income increased. This trend indicates that higher-income households could meet the 30% shelter-cost criterion at locations nearer to the metropolitan center. For instance, in 2016, a household with an annual income of $50,000 reached the shelter-affordability threshold at approximately 120.05 km from Toronto, whereas a $60,000 household reached it at 64.82 km, and a $70,000 household at 25.83 km. For households earning $80,000 and $90,000, no positive $d_1$ boundary was identified in 2016, suggesting that the fitted shelter-cost curve was already below the corresponding 30%-of-income thresholds at the metropolitan origin. A similar income gradient was observed in 2021, although the shelter-affordability boundaries extended significantly outward. The estimated $d_1$ increased from 120.05 to 162.16 km for households earning $50,000, from 64.82 to 96.27 km for those earning $60,000, and from 25.83 to 52.68 km for those earning $70,000. For an $80,000 household, a positive boundary emerged at 17.59 km in 2021, while the $90,000 threshold remained above the fitted shelter-cost function at the inner boundary. These changes suggest that increases in shelter costs between 2016 and 2021 reduced the geographic range of locations near Toronto that met the specified shelter-cost affordability criterion, with the impact being particularly significant for lower-income households.

The commuting-cost boundary, denoted as $d_2$, demonstrated an inverse relationship with household income. A higher income allows for a greater absolute expenditure before reaching the 30% threshold, resulting in a monotonic increase in the maximum distance supported by the commuting-cost criterion as income rises. In 2016, $d_2$ varied from 62.50 km for a household earning $50,000 to 112.50 km for one earning $90,000; the corresponding boundaries in 2021 ranged from 59.87 km to 107.76 km. Contrary to the outward movement observed for $d_1$, each $d_2$ boundary shifted inward between 2016 and 2021. For instance, the commuting boundary decreased from 62.50 km to 59.87 km at an annual income of $50,000 and from 112.50 km to 107.76 km at $90,000. This contraction indicates an increase in estimated automobile commuting costs between the two periods, illustrating that higher transportation costs reduced the feasible commuting distance within the specified income-based expenditure threshold.

The contrasting movements of $d_1$ and $d_2$ collectively exemplify the core spatial trade-off inherent in the affordability-zones model. The increase in shelter costs extended the inner shelter-affordability boundary outward, particularly affecting lower-income households, while the rise in automobile costs concurrently contracted the commuting-cost boundary inward. This effect is most pronounced at lower income levels. For instance, in 2016, households earning $50,000 found that shelter costs exceeded the 30% threshold only beyond approximately 120.05 km from Toronto, whereas commuting costs reached this threshold at merely 62.50 km. By 2021, this disparity had further expanded, with the respective boundaries at 162.16 km and 59.87 km. Consequently, under the model's component-specific 30% criteria, no distance simultaneously satisfies both thresholds for a $50,000 household. For a $60,000 income, the relationship shifted from $d_1$ = 64.82 km and $d_2$ = 75.00 km in 2016—indicating a relatively narrow range where both conditions could be met—to $d_1$ = 96.27 km and $d_2$ = 71.84 km in 2021, thereby eliminating the overlap. Conversely, households earning $70,000 maintained a range satisfying both conditions in both years, although it narrowed from approximately 61.67 km in 2016 (25.83–87.50 km) to 31.13 km in 2021 (52.68–83.81 km). These findings indicate that the increase in both shelter and commuting costs between 2016 and 2021 reduced the spatial range of locations meeting the model's component-specific affordability criteria, with a notably greater impact on lower-income households. It is crucial to note that these boundaries represent model-estimated financial constraints rather than actual residential choices; thus, they highlight changes in the geographic feasibility of residential locations rather than suggesting that households necessarily relocated in response to these changes.

**Table 4. Affordability zone limits**

| Annual income | 30% monthly income | $d_1$ 2016 (km) | $d_1$ 2021 (km) | $d_2$ 2016 (km) | $d_2$ 2021 (km) |
| --- | --- | --- | --- | --- | --- |
| $50,000 | $1,250.10 | 120.05 | 162.16 | 62.50 | 59.87 |
| $60,000 | $1,500.00 | 64.82 | 96.27 | 75.00 | 71.84 |
| $70,000 | $1,749.90 | 25.83 | 52.68 | 87.50 | 83.81 |
| $80,000 | $2,000.10 | | 17.59 | 100.01 | 95.79 |
| $90,000 | $2,250.00 | | | 112.50 | 107.76 |

*Note. $D_1$ represents the shelter-cost affordability boundary and $d_2$ represents the commuting-cost affordability boundary. Distances are kilometres from Toronto. Blank $d_1$ cells indicate that no economically meaningful positive-distance intersection exists.*

## 6.6 Normality of residuals

Table 5 illustrates that the examination of residuals from the quadratic shelter-cost models reveals differing distributional properties between 2016 and 2021. In the 2016 model, the Shapiro–Wilk test was not statistically significant, $W = .960$, $p = .262$, indicating no significant deviation of the residuals from normality. The residual distribution demonstrated moderate positive skewness (0.633) and relatively limited excess kurtosis (0.457), further supporting the absence of substantial violations of the normality assumption. Conversely, the residuals from the 2021 quadratic model showed a statistically significant departure from normality, $W = .914$, $p = .013$. The 2021 residuals exhibited greater positive skewness (1.149) and increased excess kurtosis (1.302), suggesting a comparatively longer upper tail and a higher concentration of observations around the center of the distribution than expected under normality. These residual diagnostics offer a more accurate assessment of the normality assumption underlying ordinary least squares inference than tests conducted on the untransformed shelter-cost variable, as regression assumptions pertain to the conditional distribution of model errors rather than the marginal distribution of the dependent variable. The results collectively support the residual normality assumption in the 2016 quadratic model, while indicating a deviation from normality in the 2021 model. Although this deviation does not invalidate the estimated regression relationships, it justifies the use of additional robustness procedures alongside conventional parametric inference. The use of parsimonious nonlinear regression models, along with complementary bootstrap methods, aligns with established principles of regression modeling. These principles prioritize flexibility in functional forms, model stability, and the reduction of overfitting (Harrell, 2015). Consequently, a bootstrap analysis was performed to further evaluate the stability of the estimated coefficients, the robustness of statistical inference, and the reliability of the quadratic specification for both census years.

**Table 5. Normality statistics for residuals of the quadratic shelter-cost models**

| Model | N | Shapiro–Wilk W |
| --- | --- | --- |
| 2016 shelter-cost model | 33 | 0.960 |
| 2021 shelter-cost model | 33 | 0.914 |

*Note. Skewness and kurtosis are bias-corrected sample estimates. Kurtosis is reported as excess kurtosis. A significant Shapiro–Wilk test ($p < .05$) indicates evidence of departure from normality.*

## 6.7 Bootstrap validation of quadratic shelter cost models

A bootstrap robustness analysis was performed to assess the stability of the quadratic shelter-cost models without exclusively depending on the normality assumption inherent in conventional ordinary least squares inference. Nonparametric case resampling with 10,000 bootstrap replications supported the quadratic specification for both 2016 and 2021. In 2016, the negative linear distance coefficient was statistically significant, $B = -8.221$, with a bootstrap 95% confidence interval [−15.654, −5.746], as was the positive quadratic coefficient, $B = 0.020$, bootstrap 95% CI [0.008, 0.046]. A similar pattern was observed in 2021, with a negative linear distance coefficient, $B = -8.375$, bootstrap 95% CI [−15.631, −4.870], and a positive quadratic coefficient, $B = 0.018$, bootstrap 95% CI [0.002, 0.045]. The bootstrap confidence intervals for the quadratic terms excluded zero in both years, indicating that the estimated curvature was robust to resampling and not solely reliant on parametric normality assumptions. The model's explanatory power remained relatively stable, with $R^2 = .740$, bootstrap 95% CI [.493, .886], in 2016 and $R^2 = .758$, bootstrap 95% CI [.520, .904], in 2021. These findings further support the quadratic representation of the relationship between distance from Toronto and monthly shelter costs. However, since the estimated minima and upward-sloping portions of the fitted curves extend partially beyond the observed 20–191 km range, the bootstrap results should be interpreted as confirming the presence of nonlinear curvature within the model rather than validating distant extrapolated affordability boundaries.

**Table 6. Bootstrap validation of the quadratic shelter-cost models**

| Model / parameter | Original estimate | Bootstrap SE | Bootstrap 95% CI |
| --- | --- | --- | --- |
| 2016 model | | | |
| Constant | 1,948.877000 | 158.905000 | [1,852.085, 2,457.936] |
| Distance | -8.221000 | 2.512000 | [−15.654, −5.746] |
| $Distance^2$ | 0.019995 | 0.009569 | [0.008243, 0.046434] |
| $R^2$ | 0.740000 | 0.100000 | [.493, .886] |
| 2021 model | | | |
| Constant | 2,141.894000 | 160.668000 | [1,966.475, 2,604.071] |
| Distance | -8.375000 | 2.663000 | [−15.631, −4.870] |
| $Distance^2$ | 0.017733 | 0.010449 | [0.002269, 0.044674] |
| $R^2$ | 0.758000 | 0.099000 | [.520, .904] |

*Note. SE = standard error; CI = confidence interval. Bootstrap results are reproduced as supplied.*

## 6.8 Car commuting changes and distance to Toronto

Table 7 illustrates the geographical variation in changes in average shelter costs, lone-driver automobile commuting, and residential migration between 2016 and 2021. Average shelter costs increased across all 23 communities, with increments ranging from 3.2% in Owen Sound to 19.8% in both Brantford and Collingwood. Despite these widespread increases, changes in automobile commuting exhibited significant spatial heterogeneity. Communities within approximately 100 km of Toronto experienced notable reductions in lone-driver commuting, including Toronto (−27.7%), Oshawa (−23.5%), Hamilton (−35.3%), and Guelph (−21.7%). Conversely, several more distant communities experienced increases, notably Woodstock (65.2%), Stratford (220.0%), Ingersoll (750.0%), and Belleville–Quinte West (1,100.0%). Although the magnitude of these increases partly reflects relatively small initial commuter populations, the geographical distribution of commuting changes suggests a potential spatial redistribution of commuting activity. These patterns broadly align with the proposed affordability-zones model, wherein rising shelter costs may enhance the relative economic attractiveness of more distant residential locations, subject to the financial constraints imposed by commuting expenditures. Residential migration exhibited a comparatively widespread pattern of growth, with increases recorded in 16 of the 18 communities for which migration data were available. Particularly substantial increases occurred in Belleville–Quinte West (68.3%), Ingersoll (58.7%), Woodstock (54.5%), and Collingwood (51.2%). Of particular theoretical significance is the observation that increasing migration was not consistently accompanied by increasing automobile commuting. For example, St. Catharines–Niagara experienced a 41.2% increase in migration alongside a 19.0% reduction in lone-driver commuting, while Norfolk experienced a 26.2% increase in migration despite a 38.0% reduction in commuting. These divergent patterns are consistent with the model's distinction between the economic incentives governing residential relocation and the financial feasibility of maintaining access to metropolitan employment through automobile commuting. As shelter affordability boundaries shift outward, households may increasingly consider more distant residential locations without necessarily maintaining their previous commuting arrangements. Collectively, these descriptive findings lend preliminary support to the economic mechanisms underlying the proposed spatial affordability-zones model, while recognizing that other factors, including employment decentralization and changing working arrangements, may also influence the observed patterns. The results provide a basis for subsequently examining whether systematic statistical relationships exist between geographical distance, changing shelter costs, residential migration, and automobile commuting.

**Table 7. Changes in car commuting, outward migration from Toronto, and average shelter costs**

| Community | Distance to Toronto (km) | Average Shelter Cost change (%) | Lone driver car commuter change (%) | Migration from Toronto 2016 | Migration from Toronto 2021 | Migration change (%) 2016-2021 |
| --- | --- | --- | --- | --- | --- | --- |
| Toronto CMA | 20.0 | 11.0 | -27.7 | | | |
| Oshawa CMA | 60.0 | 13.8 | -23.5 | | | |
| Hamilton CMA | 68.0 | 11.3 | -35.3 | | | |
| Guelph CMA | 93.0 | 9.5 | -21.7 | 3,556 | 4,261 | 19.8 |
| Brantford CMA | 103.0 | 19.8 | -9.1 | | | |
| Port Hope | 106.1 | 11.3 | -8.8 | 296 | 247 | -16.6 |
| Centre Wellington | 106.4 | 10.8 | 6.5 | 506 | 648 | 28.1 |
| Kitchener-Cambridge-Waterloo CMA | 107.0 | 10.5 | -21.4 | 7,994 | 10,298 | 28.8 |
| St. Catharines-Niagara CMA | 112.0 | 12.2 | -19.0 | 4,731 | 6,681 | 41.2 |
| Barrie CMA | 113.0 | 12.7 | -16.6 | 7,479 | 9,184 | 22.8 |
| Cobourg | 117.1 | 10.0 | -15.2 | 338 | 321 | -5.0 |
| Kawartha Lakes | 124.9 | 18.1 | -6.8 | 1,326 | 1,343 | 1.3 |
| Orillia | 130.1 | 11.9 | 12.8 | 506 | 649 | 28.3 |
| Peterborough CMA | 138.0 | 7.7 | 6.6 | 1,266 | 1,577 | 24.6 |
| Woodstock | 143.2 | 13.8 | 65.2 | 607 | 938 | 54.5 |
| Midland | 145.7 | 7.3 | -42.9 | 549 | 610 | 11.1 |
| Collingwood | 147.4 | 19.8 | 5.0 | 594 | 898 | 51.2 |
| Stratford | 149.9 | 7.5 | 220.0 | 247 | 274 | 10.9 |
| Ingersoll | 156.0 | 7.5 | 750.0 | 92 | 146 | 58.7 |
| Norfolk | 158.2 | 8.8 | -38.0 | 340 | 429 | 26.2 |
| Belleville - Quinte West CMA | 189.0 | 6.3 | 1100.0 | 794 | 1,336 | 68.3 |
| Owen Sound | 190.1 | 3.2 | -19.5 | 243 | 281 | 15.6 |
| London CMA | 191.0 | 9.6 | -48.6 | | | |

*Note.* Percentage changes in commuting and shelter costs compare 2016 with 2021. Migration percentages compare the reported annual counts for 2016–2017 and 2020–2021; they are not cumulative five-year migration changes. Missing values indicate that migration counts were not supplied. The migration series cannot be identified as migration specifically from Toronto without additional origin–destination information.

The study investigated the relationship between the distance from Toronto and the percentage change in lone-driver automobile commuting across 23 communities, employing linear, quadratic, and cubic regression models. Model comparisons revealed that the linear model offered the most parsimonious representation of the observed relationship, as evidenced by the lowest corrected Akaike information criterion and leave-one-out cross-validation error. The linear regression accounted for approximately 16.3% of the variation in commuting changes, although it did not achieve conventional statistical significance, $F(1, 21) = 4.09$, $p = .056$, $R^2 = .163$, adjusted $R^2 = .123$. The estimated association between distance and commuting changes was positive, $B = 2.69$, $SE = 1.33$, $t(21) = 2.02$, $p = .056$, 95% CI $[-0.08, 5.45]$. However, the confidence interval included zero, indicating insufficient evidence for a statistically reliable linear relationship. The scatterplot demonstrated substantial heterogeneity among communities, particularly at greater distances from Toronto. Notably, Belleville–Quinte West CMA (+1,100%), Ingersoll (+750%), and Stratford (+220%) exhibited unusually large proportional increases in commuting, primarily due to their initially small commuter populations. Conversely, London CMA (−48.6%), Midland (−42.9%), and Norfolk (−38.0%) experienced significant reductions. These extreme observations contributed to pronounced nonnormality in the regression residuals, Shapiro–Wilk $W = .738$, $p < .001$. Moreover, heteroskedasticity-robust inference did not support a statistically significant distance effect (HC3 $p = .214$). Consequently, the apparent positive relationship should be interpreted with caution and not be considered evidence that greater distance from Toronto systematically increased commuting. The model suggests a 0% change in car commuting at approximately 95 km from Toronto, where the fitted line intersects the distance axis.

Figure 6 illustrates all 23 communities, the best-fitting regression line, and its 95% confidence interval. Belleville–Quinte West, Ingersoll, and Stratford are labeled due to their substantial influence on the fitted relationship, given their unusually large percentage increases.

**Figure 6. Percentage change in car commuters to Toronto versus distance from Toronto, 2016-2021**

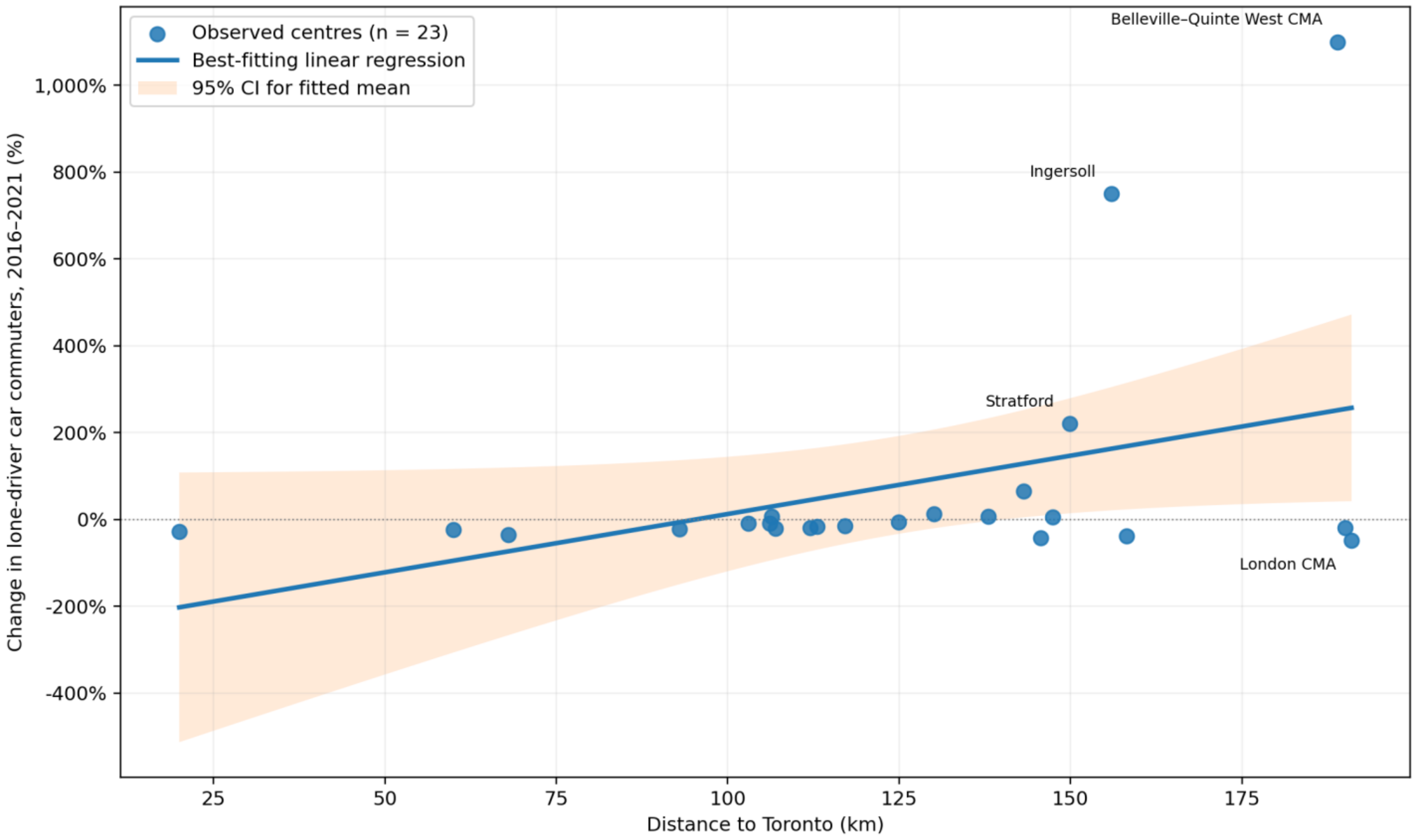

## 6.9 Descriptive analysis of spatial variations in car commuting and residential migration about a 95 km benchmark

Table 8 provides a descriptive analysis of variations in automobile commuting and residential migration across communities situated within and beyond the 95-km threshold. This threshold signifies the approximate distance at which the fitted regression predicts no change in lone-driver commuting. Communities within 95 km of Toronto exhibited a relatively uniform decline in automobile commuting, with an average reduction of 27.05% and a median reduction of 25.58%. Conversely, communities beyond this threshold demonstrated a substantially higher average change of 101.07%. However, the negative median (−8.85%) and considerable dispersion ($SD = 301.74$) indicate that this increase was disproportionately influenced by a few communities with exceptionally large proportional increases. Notably, Belleville–Quinte West (+1,100%), Ingersoll (+750%), and Stratford (+220%) experienced unusually large percentage increases from small initial commuter populations. Although a Welch independent-samples test revealed that the difference in mean percentage changes did not achieve conventional statistical significance, $t(18.07) = -1.85$, $p = .081$, 95% CI [−273.66, 17.41] for the inner-minus-outer mean difference, the observed differences in central tendency and dispersion nevertheless offer exploratory insights into the geographical heterogeneity of commuting adjustments. The smaller median decline beyond 95 km suggests a potential relative spatial redistribution of commuting activity towards more distant communities. These descriptive patterns align with the proposed affordability-zones model, which posits that rising shelter costs may enhance the relative economic appeal of peripheral residential locations, subject to income and commuting expenditure constraints. Residential migration also exhibited a higher average increase beyond the 95-km threshold (26.47%) compared to within it (19.83%), although the limited number of migration observations within the threshold restricts meaningful comparative analysis. The coexistence of increasing migration and heterogeneous commuting changes is theoretically relevant, as it underscores the model's distinction between the economic incentives for residential relocation and the financial feasibility of maintaining access to metropolitan employment. Overall, these descriptive findings are consistent with the spatial adjustment mechanisms underlying the proposed model, while positioning the 95-km threshold as an exploratory empirical reference point rather than a definitive geographical boundary requiring statistical confirmation.

**Table 8. Changes in car commuting and migration before and beyond the 95-km benchmark**

| Measure | Within 95 km | Beyond 95 km |
| --- | --- | --- |
| Number of communities | 4 | 19 |
| Mean car commuter change (%) | −27.05 | 101.07 |
| Median car commuter change (%) | −25.58 | −8.85 |
| SD, commuter change | 6.04 | 301.74 |
| Minimum commuter change (%) | −35.31 | −48.56 |
| Maximum commuter change (%) | −21.74 | 1,100.00 |
| Communities with migration data | 1 | 17 |
| Mean migration change (%) | 19.83 | 26.47 |
| Median migration change (%) | 19.83 | 26.18 |
| SD, migration change | Not estimable | 23.05 |

*Note.* All change measures are percentages, and standard deviations are expressed in percentage points. The means give equal weight to each community, regardless of its initial commuter or migrant population.

Table 10 displays the statistical comparison of commuter changes across the 95-km benchmark. Given the substantial differences in size and variability between the groups, Welch's independent-samples t-test is more appropriate than the equal-variance Student's t-test. Additionally, the Mann–Whitney test was conducted, along with a sensitivity analysis using logarithmic changes in commuter counts. These complementary analyses demonstrated variations in the distributions of commuting changes. A Mann–Whitney test revealed a statistically significant difference between the groups, $U = 12$, $p = .035$. Similarly, a Welch test, which employed logarithmic changes in commuter counts, was statistically significant, $t(19.50) = -2.55$, $p = .019$. The conventional Welch test revealed a mean difference of 128.12 percentage points (beyond 95 km minus within 95 km), with a 95% confidence interval of [−17.41, 273.66]. As this interval encompasses zero, the evidence is inadequate to assert a difference in arithmetic mean percentage changes at the .05 significance level. Conversely, the rank-based and logarithmic analyses demonstrate a statistically significant difference between the groups. This indicates that the results are sensitive to the measurement scale and to exceptionally large percentage changes.

These findings suggest that the observed spatial difference is sensitive to the outcome measure and the impact of extreme percentage changes. Therefore, the results offer exploratory evidence of differing commuting patterns across the benchmark, yet they do not confirm a statistically reliable difference in arithmetic mean percentage changes.

**Table 10. Statistical comparison of commuter changes across the 95-km benchmark**

| Test | Test statistic | $p$ |
|---|---|---|
| Welch's $t$ test, percentage change | $t(18.07) = -1.85$ | 0.081 |
| Mann–Whitney $U$ test | $U = 12$ | 0.035 |
| Welch's $t$ test, log commuter-count change | $t(19.50) = -2.55$ | 0.019 |
| Welch's $t$ test, excluding changes above 200% | $t(18.00) = -2.42$ | 0.027 |

*Note.* Tests are two-sided. The Mann–Whitney test compares rank distributions rather than directly testing equality of arithmetic means. The last row is an exploratory sensitivity analysis, not a replacement for the full-sample test.

The analysis of migration patterns was limited by the availability of data. Of the four communities situated within a 95 km radius, only the Guelph CMA provided migration data, showing an increase of 19.83% from 2016–2017 to 2020–2021. In contrast, the 17 communities with available migration data located beyond 95 km demonstrated a mean increase of 26.47% ($SD = 23.05$). Despite the positive descriptive difference, the lack of multiple observations within the inner group precluded a valid conventional comparison of mean migration changes.

The findings provide an initial spatial analysis of the relationship between commuting behavior and residential mobility. Notably, commuting declines are more consistent within a 95 km radius, in contrast to the varied changes observed at greater distances from Toronto. However, it is important to note that the benchmark was derived from the same commuting data used for group comparisons, and thus should not be considered an independently validated geographic threshold. Consequently, the results should be viewed as exploratory evidence regarding the spatial distribution of commuting changes, rather than as confirmation of a distinct boundary influencing residential mobility.

## 6.10 Migration from Toronto to other communities

Figure 7 depicts a positive linear correlation between the distance from Toronto and the percentage change in residential migration from Toronto between 2016 and 2021. The regression analysis indicates that each additional kilometer from Toronto corresponds to an estimated increase of 0.336 percentage points in migration growth. Nonetheless, the substantial dispersion of data points around the regression line suggests that distance alone offers limited explanatory power ($R^2 = .174$), with the relationship not reaching statistical significance, $F(1, 16) = 3.38$, $p = .085$. Extrapolating the regression line reveals a theoretical zero-crossing point at 57.27 km, indicating a potential spatial transition from declining to increasing migration growth. Notably, this distance closely aligns with the previously estimated 2021 individual commuting affordability boundary of 56.99 km. Although this numerical similarity merits further investigation, the expanding 95% confidence band in the extrapolated region underscores the uncertainty surrounding the estimated boundary. Therefore, the 57.27-km threshold should be regarded as an exploratory spatial benchmark rather than a definitive migration boundary. Nonetheless, the overall positive trend suggests that geographically distant communities may have experienced greater relative migration growth, potentially influenced by factors such as housing affordability, evolving employment arrangements, and residential preferences.

**Figure 7. Percentage change in migration from Toronto versus distance to Toronto (km)**

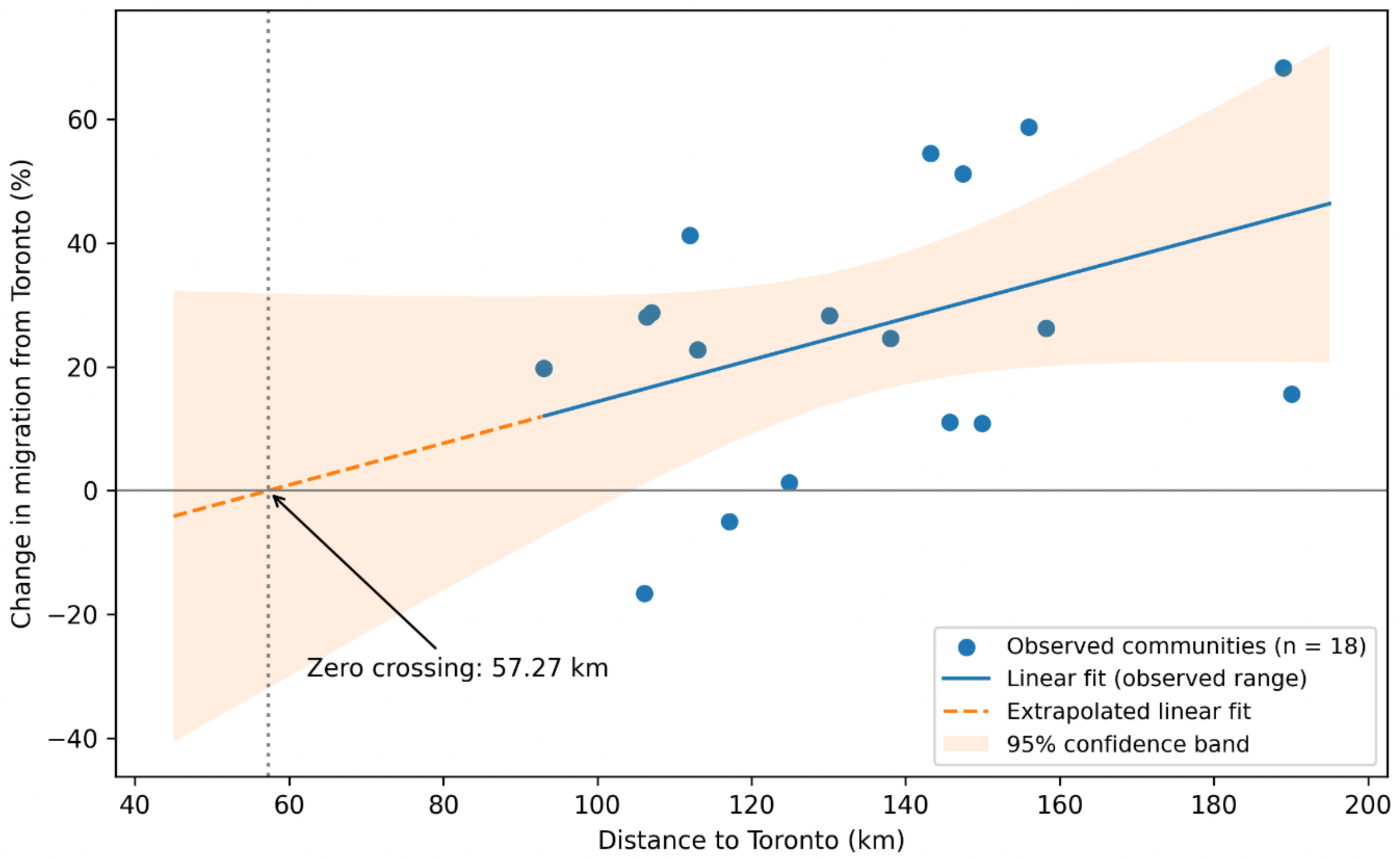

## 6.11 Spatial affordability boundaries and their implications for residential mobility and commuting behavior

The comparative analysis of the theoretical and empirically estimated spatial boundaries presented in Table 11 provides insight into the changing relationship between shelter costs, household purchasing capacity, commuting expenditures, and residential mobility between 2016 and 2021. The estimated commuting affordability boundary for individuals increased from 50.71 km in 2016 to 56.99 km in 2021, representing an outward displacement of 6.28 km, or approximately 12.4%. Similarly, the corresponding household affordability boundary increased from 109.99 km to 124.16 km, representing an outward displacement of 14.17 km, or 12.88%. These changes demonstrate that income growth partially offset the effects of rising shelter and transportation expenditures, thereby extending the geographical range within which commuting to Toronto remained financially feasible under the model. However, the considerable separation between individual and household affordability boundaries also demonstrates that the spatial extent of residential location opportunities is conditional upon income. Consequently, affordability zones should not be regarded as geographically fixed regions but rather as dynamic economic spaces whose boundaries respond to changes in income, shelter costs, and transportation expenditures.

**Table 11. Comparison of empirical migration, commuting, and theoretical affordability spatial boundaries**

| Spatial boundary | Distance (km) |
| --- | --- |
| Individual commuting affordability, 2016 | 50.71 |
| Individual commuting affordability, 2021 | 56.99 |
| Estimated zero change in migration | 57.27 |
| Estimated zero change in car commuters | 95.44 |
| Household commuting affordability, 2016 | 109.99 |
| Household commuting affordability, 2021 | 124.16 |

The comparative-static model depicted in the figure offers a theoretical framework for understanding how variations in shelter expenditures can affect the spatial distribution of residential demand. When the shelter-cost function shifts upward from $(R(d)_t)$ to $(R(d)_{t+1}$, while maintaining constant income and commuting expenditures, the inner shelter affordability boundary, $d_1$, moves further from the urban centre. This results in an expanded geographical interval between the urban centre and $d_1$, thereby increasing the spatial extent of shelter unaffordability for households at a specific income level. Households that previously resided near the original affordability boundary may face heightened financial pressure, prompting an economic incentive to relocate to alternative residential areas farther from Toronto. This mechanism partially explains the observed increase in migration towards more distant communities. Notably, the model does not necessitate a decrease in absolute shelter expenditures in destination communities; rather, residential relocation may remain economically viable when shelter expenditures in alternative locations are relatively lower than those associated with remaining closer to the urban centre.

The implications for the outer shelter affordability boundary, $d_2$, are significant. Assuming a convex shelter-cost function, an increase in shelter expenditures, while holding income constant, results in the outward movement of the inner boundary and the inward movement of the outer boundary. This dynamic contracts the geographical interval over which shelter remains affordable. The consequent reduction in the distance between $d_1$ and $d_2$ signifies a contraction in the spatial availability of affordable housing opportunities. Furthermore, substantial increases in shelter expenditures or inadequate household income may eliminate this interval entirely. The individual income analysis for 2016 exemplifies this condition, where the specified affordability threshold fell below the minimum predicted shelter cost, leading to the absence of a shelter affordability boundary. This finding enhances the model's explanatory capacity by illustrating that residential relocation alone may not resolve housing unaffordability among lower-income individuals. Conversely, increases in income elevate the affordability threshold and may expand the interval between $d_1$ and $d_2$, partially or fully counteracting the contraction caused by rising shelter expenditures. Thus, the evolution of affordability zones depends on the relative magnitudes of changes in shelter costs and household purchasing capacity.

The empirically derived migration and commuting boundaries offer complementary insights into these theoretical dynamics. The estimated zero-change migration boundary of 57.27 km closely aligns with the 2021 individual commuting affordability boundary of 56.99 km. In contrast, the zero-change boundary for automobile commuters is significantly farther from Toronto, at 95.44 km. Although the numerical similarity between the migration boundary and the individual commuting affordability boundary does not constitute statistical validation, it supports the notion that residential mobility is influenced by the interplay of housing costs, transportation expenses, and individual purchasing power. The geographical distance of 38.17 km between the estimated migration and commuter-change boundaries further indicates that residential relocation and automobile commuting may represent distinct, yet economically interconnected, responses to evolving regional affordability conditions. Individuals relocating beyond the migration boundary may not necessarily continue employment in Toronto or maintain their previous commuting patterns, especially when transportation costs become increasingly burdensome relative to income.

The changes observed in automobile commuting and residential migration from 2016 to 2021 align with the spatial adjustment mechanisms proposed by the model. Communities in closer proximity to Toronto generally experienced reductions in automobile commuting, while several more distant communities saw significant percentage increases in both commuting and migration. Additionally, the descriptive analysis indicated progressively greater average migration growth among communities that met the household commuting affordability constraint in both census years, those newly meeting the constraint in 2021, and those exceeding the constraint in both years. This pattern implies that the economic incentives of obtaining relatively less expensive housing may extend beyond the geographical boundaries of traditional daily commuting affordability. Consequently, the model aids in distinguishing between the spatial conditions affecting residential location and those governing continued economic participation in a central employment market. Residential relocation may thus be accompanied by adjustments in employment location, commuting frequency, transportation mode, or remote and hybrid working arrangements.

From a regional economic perspective, the proposed model offers a framework for comprehending how alterations in housing markets may influence the spatial redistribution of population and commuting activities. An increase in the geographical distance between the urban center and $d_1$ heightens the economic impetus for outward residential migration, whereas modifications in the interval between $d_1$ and $d_2$ affect the geographical accessibility of affordable residential options. Concurrently, changes in the commuting affordability boundary, $d_3$, dictate the extent to which households relocating further from the urban center can maintain economic connectivity to its employment market via automobile commuting. The interaction among these boundaries provides a mechanism through which variations in shelter expenditures may contribute to residential decentralization, the redistribution of housing demand, and alterations in regional commuting patterns. Consequently, the model transcends a conventional analysis of housing affordability by explicitly incorporating the spatial trade-off between shelter and transportation expenditures.

Despite limitations imposed by sample size, statistical uncertainty, and the need for extrapolation to estimate certain spatial boundaries, the observed patterns offer initial descriptive evidence supporting the economic mechanisms of the proposed affordability-zones framework. The framework's primary contribution is not in predicting exact geographical boundaries but in identifying the economic conditions that lead to the emergence, expansion, contraction, or disappearance of these boundaries. By incorporating shelter costs, commuting expenses, income, and geographical distance into a cohesive analytical model, it provides a generalizable method for analyzing residential location decisions and regional population redistribution. Consequently, its applicability extends beyond Toronto to other metropolitan areas characterized by geographically varied housing costs, concentrated employment opportunities, and significant interregional commuting. In this context, the affordability-zones model offers a theoretical basis for partially explaining how changes in regional housing markets affect the spatial organization of residential demand, labor mobility, and metropolitan economic activity.

## 6.12 Comparative-Static Analysis of Spatial Affordability Zones, Residential Migration, and Commuting Behavior

The comparative-static effects outlined in Table 12 illustrate the dynamic characteristics of the proposed spatial affordability-zones model. Variations in shelter costs and income affect both the location and geographical scope of shelter affordability boundaries. In contrast, changes in driving costs directly impact the commuting affordability boundary without necessarily modifying the spatial distribution of shelter costs. An increase in shelter expenditures results in the expansion of the inner unaffordable zone and a contraction of the geographical range within which shelter remains affordable, thereby exerting economic pressure towards residential decentralization. Conversely, an increase in income broadens the geographical availability of affordable residential options while simultaneously extending the maximum affordable commuting distance. These relationships indicate that the spatial effects of rising shelter expenditures may be partially or entirely counterbalanced by corresponding increases in household purchasing power.

**Table 12. Comparative-Static Analysis of Spatial Affordability Zones, Residential Migration, and Commuting Behavior**

| Variable change | Effect on shelter-cost curve $R(d)$ | Effect on $d_1$ distance boundary | Effect on $d_2$ distance boundary | Predicted migration effect | Predicted change in car commuting to urban centre |
| --- | --- | --- | --- | --- | --- |
| Shelter costs increase | Upward shift | Increases (outward) | Decreases (inward) | Increased incentive for outward migration toward relatively less expensive communities | Potential increase in long-distance commuting following relocation; possible overall decline if commuting becomes unaffordable |
| Shelter costs decrease | Downward shift | Decreases (inward) | Increases (outward) | Reduced incentive for outward migration; potential inward migration | Potential reduction in long-distance commuting as housing closer to the urban centre becomes more affordable |
| Income increases | No direct change: affordability threshold shifts upward | Decreases (inward) | Increases (outward) | Expanded residential location opportunities; reduced necessity for affordability-driven migration | Potential increase in commuting activity and maximum affordable commuting distance |
| Income decreases | No direct change: affordability threshold shifts downward | Increases (outward) | Decreases (inward) | Increased pressure to relocate toward less expensive communities; reduced availability of affordable destinations | Potential reduction in commuting activity and maximum affordable commuting distance |
| Driving costs increase | No direct change | Unchanged | Unchanged | Reduced incentive to relocate farther from the employment centre; potential inward migration or relocation closer to alternative employment centres | Reduced incentive for long-distance automobile commuting; potential substitution toward alternative transportation modes |
| Driving costs decrease | No direct change | Unchanged | Unchanged | Increased incentive for outward migration as more distant residential locations become economically accessible | Potential increase in long-distance automobile commuting and maximum affordable commuting distance |

An important feature of the model is its ability to distinguish between the economic incentives governing residential migration and those governing automobile commuting. Although rising shelter expenditures may encourage outward residential migration, increasing transportation expenditures may simultaneously discourage long-distance commuting to the central employment market. Consequently, outward migration need not be accompanied by a corresponding increase in automobile commuting. This distinction enhances the general applicability of the model as a regional economic framework by accommodating potentially divergent changes in residential location, population distribution, and commuting behavior. Moreover, the model recognizes that sufficiently adverse changes in shelter costs, income, or transportation expenditures may eliminate the geographical overlap between shelter and commuting affordability zones, thereby constraining residential and employment location opportunities, particularly among lower-income individuals and households.

## 7. Discussion

The principal contribution of this study lies in the theoretical and empirical enhancement of the spatial affordability framework introduced by Berry (2022). This research provides a thorough analysis of the comparative-static properties of affordability boundaries, evaluates the statistical robustness of the estimated spatial shelter-cost relationships, and examines the implications of shifting affordability zones on residential migration and commuting behavior. The findings of this study offer both empirical and theoretical validation for conceptualizing housing affordability as a dynamic spatial interaction among shelter costs, commuting expenses, household income, and residential location. The statistically significant nonlinear associations between shelter costs and distance from Toronto in both 2016 and 2021 are consistent with classical bid-rent theory, which conceptualizes residential location as a balance between housing expenditures and access to central employment opportunities (Alonso, 1964; Mills, 1967; Muth, 1969). Furthermore, the persistence of significant quadratic coefficients after bootstrap resampling supports the representation of shelter costs as a convex spatial function, although the estimated turning points exceed the observed geographical range. The decreasing marginal reductions in shelter costs with increasing distance have substantial economic implications, particularly when automobile commuting expenses rise proportionally with distance. These findings reinforce the arguments presented by Coulombel (2018), Mattingly and Morrissey (2014), and Guerra and Kirschen (2016) that housing affordability cannot be adequately assessed without considering transportation expenditures. This study contributes to the existing literature by delineating these economic relationships into explicit spatial boundaries that define the geographical conditions under which residential locations become financially viable or unviable.

The proposed model makes a significant contribution by demonstrating that affordability zones are not geographically fixed nor economically uniform across different income groups. The comparative-static analysis reveals that increasing shelter expenditures can push the inner boundary of shelter affordability outward, while rising commuting costs simultaneously contract the feasible commuter zone. Conversely, income growth can partially or fully mitigate these effects by easing the financial constraints on residential location. The estimated affordability boundaries indicate that significant adverse changes in shelter and transportation expenditures may eliminate the geographical overlap between shelter and commuting affordability zones, particularly for lower-income households. This finding builds on the arguments of Stone (2006), Kutty (2005), and Gan and Hill (2009) regarding the limitations of conventional income-ratio measures by showing that affordability constraints also have a crucial spatial dimension. Furthermore, identifying a critical income threshold below which shelter affordability cannot be achieved solely through geographical relocation suggests that residential decentralization is not necessarily an effective solution to housing unaffordability. Instead, affordability may constitute a structural constraint resulting from the relationship between household purchasing capacity and the regional distribution of essential expenditures. The changes observed in residential migration and automobile commuting from 2016 to 2021 offer preliminary descriptive evidence supporting the spatial adjustment mechanisms of the proposed model. The overall reduction in automobile commuting in communities nearer to Toronto, coupled with heightened migration activity and more varied commuting changes in geographically distant communities, aligns with the hypothesis that housing-market pressures may drive residential decentralization (Ahrens & Lyons, 2021; Alonso, 1964). Nevertheless, the geographical disparity between the estimated migration and commuting transition points indicates that residential mobility and ongoing commuting to the metropolitan employment center may represent distinct economic responses to evolving affordability conditions. This interpretation aligns with research highlighting the impact of income, transportation costs, accessibility, and urban structure on commuting behavior (Carra et al., 2016; Crane, 2000; Ewing & Cervero, 2010). Although the statistical uncertainty surrounding the estimated transition points prevents definitive conclusions, the model offers a plausible economic rationale for why increased residential migration toward peripheral communities may not necessarily result in proportional increases in metropolitan-bound automobile commuting.

The primary theoretical contribution of this study is the integration of established economic relationships into a cohesive spatial framework. This framework elucidates how affordability zones emerge, expand, contract, or disappear in response to evolving economic conditions. Classical urban economic theory traditionally explains residential location choices through the trade-off between housing costs and employment accessibility. In contrast, contemporary affordability research highlights the combined burden of housing and transportation expenses. The proposed model advances these perspectives by delineating the spatial boundaries through which these relationships may affect residential mobility and regional economic adjustments (Alonso, 1964; Coulombel, 2018; Muth, 1969; Yinger, 2021). By employing the graphical and comparative-static analytical methods of microeconomics to the spatial organization of metropolitan regions (Bilas, 1967; Varian, 1992; Viner, 1931), the model offers a concise and potentially adaptable framework for partially explaining residential decentralization, the geographical redistribution of housing demand, and evolving commuting patterns. Its broader significance lies not in forecasting specific migration outcomes, but in identifying the economic conditions under which changes in housing markets, transportation expenditures, and income alter the geography of residential affordability and access to metropolitan employment.

## 8. Implications for Management

The conceptual–empirical model suggests that housing affordability cannot be adequately captured by a simplistic "move farther out to pay less" narrative. Instead, the model posits a U-shaped shelter-cost schedule coupled with an increasing commuting-cost schedule, indicating that households may experience affordability pressures in two distinct shelter-cost zones: the inner zone near the core, characterized by high shelter costs but low commuting costs, and the far-periphery zone, where both shelter and commuting costs are high. This model advocates for place-specific interventions rather than uniform affordability strategies. In the inner zone, affordability pressures are primarily driven by shelter costs, thus supporting policies aimed at expanding effective supply or reducing price pressures in accessible areas, such as zoning reform, infill development, and transit-oriented development. This aligns with evidence that supply constraints exacerbate price growth and affordability issues in high-demand regions (Glaeser & Gyorko, 2018). Conversely, in the outer zone, the model highlights that affordability can decline even at greater distances, suggesting that peripheral affordability strategies should address both shelter and transport costs. This can be achieved through improved transit connectivity, employment decentralization strategies, or integrated housing–transport planning, as commuting costs can negate or surpass housing savings (Alonso, 1964; Brueckner, 2011). Furthermore, the use of a 30 percent income benchmark in the diagram underscores a measurement implication: while ratio rules can serve as a useful screening tool, they risk misclassifying hardship when nonhousing necessities, particularly transportation, or residual income needs vary significantly across households and regions (Stone, 2006).

From a managerial and operational standpoint, the proposed model provides a practical framework for spatial segmentation and strategic decision-making among housing providers, urban planners, and employers. For housing organizations and municipal housing departments, the estimated affordability boundaries can guide the geographical targeting of housing subsidies, subsidy depth, unit mix, and tenure options. This approach acknowledges that demand for affordable housing is not necessarily concentrated at the metropolitan periphery, especially where increased transportation expenditures negate potential shelter-cost savings. For employers and workforce planners, the model indicates that recruitment and retention challenges may occur in both high-cost central areas and more distant commuting zones, where transportation costs and travel times impose additional financial and temporal burdens on households. These considerations highlight the importance of coordinated strategies, including location-efficient employment siting, commuter benefits, and flexible working arrangements, which may reduce commuting expenditures without necessitating household relocation to higher-cost central areas (Alonso, 1964; Brueckner, 2011). Furthermore, transportation policies aimed at reducing commuting expenditures may expand the geographical extent of financially feasible residential locations; however, their broader implications should be assessed alongside potential adjustments in housing demand, land rents, migration, and employment, given the interdependent nature of urban land and labour markets (Zenou, 2011). The primary managerial implication is that residential and employment location decisions should be evaluated within a generalized cost-minimization framework that jointly considers shelter and transportation expenditures. From a policy perspective, affordability should thus be addressed through integrated housing, transportation, and employment strategies rather than through interventions focused solely on conventional shelter affordability thresholds (Glaeser & Gyourko, 2018; Stone, 2006).

## 9. Directions for future research

Future research should broaden the empirical application of the proposed spatial affordability-zones model to additional metropolitan regions to assess its generalizability across diverse housing markets, employment structures, transportation networks, and demographic conditions. While the current study investigates the spatial relationship between shelter costs, commuting expenditures, income, and residential mobility within the Toronto region, the theoretical framework is not geographically confined. Comparative analyses across metropolitan regions could determine whether similar affordability boundaries manifest under varying economic and geographical conditions and whether their shifts over time align with changes in residential migration and commuting behavior. In alignment with Litman's (2017) broader conceptualization of location affordability, future research could expand the proposed framework to include multimodal transportation expenditures, accessibility to essential services, and both fixed and variable costs associated with automobile ownership. These extensions would enable the estimation of affordability boundaries specific to transportation modes and offer a more comprehensive depiction of the economic implications of residential location. Additionally, longitudinal analyses incorporating further census periods and more geographically detailed observations would allow researchers to evaluate the stability of the estimated shelter-cost functions, identify structural changes in spatial affordability relationships, and assess the model's predictive capacity. Particular emphasis should be placed on empirically verifying the existence and location of the outer shelter affordability boundary and determining whether the estimated spatial thresholds align with observable changes in residential location decisions. Future studies might also utilize spatial econometric techniques, longitudinal regression models, and quasi-experimental research designs to address spatial interdependence, unobserved regional heterogeneity, and the potential endogeneity of shelter costs, migration, and commuting behavior.

Further refinement of the model could integrate a wider array of household characteristics, transportation expenditures, and employment arrangements. Instead of solely depending on average household and individual incomes, researchers could estimate affordability thresholds across various income distributions, household compositions, housing tenure categories, and occupational groups to discern diverse exposure to spatial affordability constraints. Incorporating alternative transportation modes, commuting frequency, travel time, vehicle ownership costs, and remote and hybrid working arrangements would offer a more comprehensive depiction of the economic costs associated with residential location. Identifying critical income thresholds below which shelter affordability cannot be achieved through geographical relocation, as well as the economic conditions under which the geographical overlap between shelter and commuting affordability zones is eliminated, holds particular theoretical significance. Future research could also relax the assumption of a single central employment market by extending the framework to polycentric metropolitan regions, where households may concurrently evaluate alternative residential and employment locations. Building on the theoretical framework of Zenou (2011), which highlights the interdependence of transportation costs, migration, and urban land and labor markets, subsequent extensions could incorporate endogenous relationships among residential migration, regional housing demand, shelter costs, wages, and employment decentralization. Such an extension would enable the examination of feedback mechanisms through which changes in spatial affordability influence residential and employment location decisions, potentially leading to further adjustments in affordability-zone boundaries. Incorporating these dynamic relationships would advance the proposed model beyond its current comparative-static framework toward a more comprehensive regional economic model, thereby enhancing its relevance to urban and regional planning, affordable housing policy, transportation infrastructure investment, and the evaluation of policy interventions aimed at improving geographical access to housing and employment opportunities.

## 10. Limitations

While the proposed spatial affordability-zones model offers significant theoretical and empirical insights, it is not without limitations. Primarily, the model presupposes a simplified regional economic framework, characterized by a central employment market, a continuous shelter-cost function, and commuting expenses that increase proportionally with distance. However, in reality, metropolitan areas often feature multiple employment centers, diverse housing markets, and transportation networks that result in considerable variations in accessibility and travel costs. Thus, geographical distance alone may not fully encapsulate the economic costs associated with residential location choices. Furthermore, the use of quadratic shelter-cost functions imposes a predetermined functional form on the spatial distribution of shelter expenditures. Although these quadratic specifications exhibited statistically significant explanatory power in both census years, the estimated minimum shelter-cost points extended beyond the observed geographical range, thereby limiting empirical validation of the outer shelter affordability boundary. Additionally, the estimated zero-change migration boundary of 57.27 km was derived through extrapolation and should be interpreted with caution. To address these limitations, the study could be expanded to cover a broader geographical area, incorporate additional observations near the estimated boundaries, and assess alternative functional specifications.

Furthermore, the integration of multiple employment centers, actual road-network distances, travel times, and alternative transportation modes would yield a more accurate depiction of regional accessibility and residential location choices (Giuliano & Small, 1993). The use of a uniform 30% income threshold for shelter and commuting expenditures separately constitutes a simplifying assumption rather than a universally applicable affordability measure. Future research could incorporate combined housing and transportation expenditure thresholds, residual-income measures, and household-level expenditure data, differentiated by income, housing tenure, and household composition. Although the application of standardized income-based affordability thresholds facilitates comparative-static analysis and the identification of spatial affordability boundaries, such thresholds represent a simplification of heterogeneous household expenditure requirements. Residual-income approaches, including the Minimum Income Standard framework proposed by Padley et al. (2019), recognize that the proportion of income available for housing varies according to household composition, income, and other essential expenditures. Accordingly, the affordability boundaries estimated in the present study should be interpreted as conditional upon the specified affordability criteria rather than as universal measures of household financial feasibility. These refinements would mitigate the limitations of aggregate affordability measures and more effectively capture the financial trade-offs faced by economically diverse households (Ganning, 2017).

Second, the empirical analysis is limited by its geographical scope, relatively small sample sizes, and reliance on aggregate census data. The limited sample sizes may constrain the statistical power to identify weaker relationships, thereby increasing the likelihood of Type II errors (Cohen, 1988). While the shelter-cost regressions exhibited significant explanatory power, the smaller samples available for commuting and migration analyses restricted statistical power and the reliability of the estimated spatial thresholds. Additionally, unusually large percentage changes in automobile commuting among communities with small initial commuter populations may disproportionately affect regression estimates and between-group comparisons. The use of aggregate community-level data also restricts the extent to which individual residential location decisions can be inferred from regional patterns. These limitations could be mitigated through the use of larger, geographically disaggregated longitudinal datasets, household-level microdata, alternative model specifications, and sensitivity analyses incorporating logarithmic changes and population-adjusted migration and commuting rates. Furthermore, the observational nature of the study does not allow for definitive causal attribution, particularly given the potential reciprocal relationships among shelter costs, residential migration, housing demand, and employment location. Spatial econometric techniques and quasi-experimental research designs could enhance the identification of these relationships while accounting for spatial dependence and endogeneity (Gibbons & Overman, 2012; LeSage & Fischer, 2008). An additional consideration is that the 2016–2021 observation period includes the COVID-19 pandemic, during which changes in remote working arrangements may have independently influenced residential migration and automobile commuting. Recent research indicates that remote working has contributed to the decentralization of economic activity and residential demand, potentially weakening conventional relationships between residential and employment locations (Ramani et al., 2024). Incorporating additional pre- and post-pandemic observations, employment characteristics, and commuting frequency would thus help distinguish the effects of changing shelter affordability from broader structural changes in labor markets. Despite these limitations, the proposed model remains a valuable analytical framework for identifying the economic mechanisms through which changes in shelter costs, income, and transportation expenditures may influence the spatial organization of residential demand and regional labor mobility. Its primary contribution should therefore be viewed as providing a theoretically grounded, empirically informed explanation of regional spatial adjustment rather than a deterministic prediction of residential migration and commuting behavior.

## 11. Funding

This research did not receive any specific grant from funding agencies in the public, commercial, or not-for-profit sectors.

## 12. Conflict of interest

The authors have declared no conflict of interest.